\documentclass[fp,twocolumn]{jpsj3}
\usepackage{txfonts}
\usepackage{mathrsfs}
\usepackage{graphicx}
\usepackage{amssymb} 
\usepackage{amsmath}
\usepackage{amsfonts}
\usepackage{booktabs}
\usepackage{color}
\usepackage{xcolor} 
\def\dimp{$\delta_{\rm imp}$}
\newcommand{\lsim}
 {\ \raise.35ex\hbox{$<$}\kern-0.75em\lower.5ex\hbox{$\sim$}\ }
\newcommand{\gsim}
 {\ \raise.35ex\hbox{$>$}\kern-0.75em\lower.5ex\hbox{$\sim$}\ }
\def\journal #1#2#3#4{#1 {\bf #2}, #3 (#4)}

\def\JPConfS{J.\ Phys.:\ Conf.\ Ser.}

\def\JPSJ{J.\ Phys.\ Soc.\ Jpn.}
\def\JPSCP{JPS Conf.\ Proc.}

\def\NJP{New J.~Phys.}

\def\NP{Nat.~Phys.}

\def\PR{Phys.\ Rev.}

\def\PRB{Phys.\ Rev.\ B}

\def\PRL{Phys.\ Rev.\ Lett.}

\def\RMP{Rev.\ Mod.\ Phys.}

\def\SST{Supercond.~Sci.~Technol.}

\def\EPJB{Eur.\ Phys.\ J.\ B}

\title{
Impurity-Induced Mott Transitions in Partially-Filled Bands 
}

\author{
Hisatoshi Yokoyama\thanks{E-mail, yoko@cmpt.phys.tohoku.ac.jp}$^1$,  
Kenji Kobayashi$^2$, Tsutomu Watanabe$^2$, and Masao Ogata$^{3,4}$ 
}

\inst{
$^1$Department of Physics, Tohoku University, Aoba-ku, Sendai, 
980-8578, Japan \\
$^2$Department of Natural Science, Chiba Institute of Technology, 
Narashino, 275-0023, Japan \\
$^3$Department of Physics, University of Tokyo, Bunkyo-ku, Tokyo 113-0033, 
Japan \\
$^4$National Institute of Advanced Industrial Science and Technology (AIST), 
Tsukuba, 305-8568, Japan
}

\abst{
We study the effects of point-type impurity potentials ($V$) on 
antiferromagnetic (AF) and paramagnetic (PM) states to 
show that filling-control (FC)-type Mott transitions 
actually arise and 
to clarify their mechanisms in the Hubbard model ($U\ge 0$) 
on a square lattice with diagonal transfer integrals ($t'$). 
It is assumed that $V$ is an AB-alloy type and the impurities are randomly 
distributed. 
A variational Monte Carlo method is applied to this model. 
Effects of band renormalization and screening of $V$ owing to electron 
correlation are introduced into the one-body part of the 
trial states. 
We study the dependences of various quantities on 
the model parameters: $U/t$, 
$V/t$, $t'/t$, doping rate $\delta$ ($>0$), and impurity density \dimp, 
and draw phase diagrams in the $U$-$V$ and \dimp-$V$ planes. 
Impurity effects are sensitive to the value of 
\dimp/$\delta$ as well as $V/t$.
In repulsive cases ($V>0$), FC-type Mott transitions 
occur at $V=V_{\rm M}$ [$\sim 0.5t$ (AF), $\sim 3t$ (PM)] for 
\dimp/$\delta\ge 1$. 
When \dimp$/\delta=1$, the ground state remains insulating 
for $V_{\rm M}<V<\infty$, and when \dimp$/\delta>1$, it 
changes into another conductive state for 
$V>V_U^+$ [$\sim U$ (AF), $U-3t$ (PM)]. 
For $t'/t>0$ (electron-doped cases), tendency toward insulating behavior 
is stronger than for $t'/t<0$ (hole-doped cases). 
In contrast, for attractive potentials ($V<0$), the states 
continue to be conductive, although magnetic transitions 
sometimes arise. 
The mechanism of the FC-type Mott transitions is intuitively intelligible 
and has aspects analogous to heavy electron systems. 
}

\begin{document}
\maketitle

\section{Introduction\label{sec:intro}}
\begin{figure}[t]
\begin{center} 
\vskip 0mm
\hskip -0mm
\includegraphics[width=5.0cm,clip]{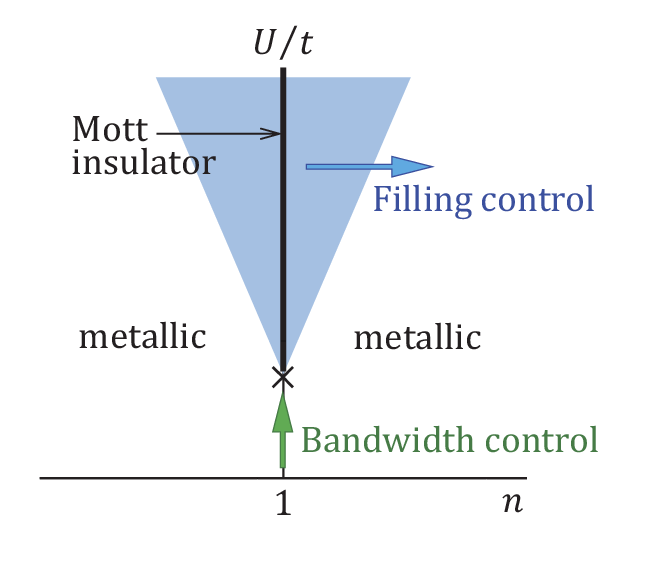} 
\end{center} 
\vskip -6mm
\caption{(Color online) 
Schematic phase diagram of Mott transitions in the space of electron-density 
($n$) and correlation strength ($U/t$) on the basis of Hubbard model 
(adapted from Fig.~1 in Ref.~\citen{Imada}). 
In the shadowed (pale) area, the state, which is metallic for uniform 
cases, possibly becomes Mott insulating owing to the effects of impurities. 
The cross at half filling indicates the Mott transition point $U_{\rm c}/t$.
}
\label{fig:Mott} 
\vskip -5mm
\end{figure}

Metal-insulator transitions arising in strongly correlated electron systems 
(Mott transitions)\cite{Mott} have been actively studied\cite{Imada} 
with reference to high-temperature superconductivity, heavy electrons, and 
colossal magnetoresistance, etc. 
So far, most theoretical studies on Mott transitions have discussed 
bandwidth-control (BWC)-type transitions,\cite{BWC,YOT,Sorella,YMO} in 
which the correlation strength ($U/t$) is varied with the 
density of conduction electrons $n$ 
fixed at half filling ($n=1$), as shown with a vertical (green) arrow in 
Fig.~\ref{fig:Mott} ($n=N/N_{\rm s}$; $N$: number of electrons, 
$N_{\rm s}$: number of conduction sites). 
Through these studies, the essence of Mott transitions was grasped 
up to a quantitative level.
At the same time, it was theoretically found that uniform electronic 
systems (or those without disorders such as defects and 
impurities) of $n\ne 1$ (or $0, 2$) never become insulating, even if 
the electron correlation is sufficiently large. 
\par

In contrast, it is common that actual materials of $n\ne 1$ exhibit 
Mott-insulating behavior; for instance, cuprate 
superconductors\cite{cuprate} remain insulating up to certain finite 
carrier densities, when holes or electrons are doped 
into the conducting (CuO$_2$) planes as charge carriers, 
as shown with the pale blue area in Fig.~\ref{fig:Mott}. 
Note that cuprate superconductors are doped 
through chemical substitution. 
Therefore, the oppositely charged dopant atoms 
sit in the block layers intervening between the CuO$_2$ 
layers, and work as sources of random impurity potentials. 
Namely, cuprate superconductors are intrinsically disordered systems. 
For most other doped Mott insulators, the situations 
are similar. 
Thus, it is crucial to take account of effects of disorder 
to study the filling-control (FC)-type Mott transition, in which 
the correlation 
strength is fixed and $n$ varied [horizontal (blue) arrow in 
Fig.~\ref{fig:Mott}]. 
\par

Although the importance of disorder for FC-type Mott 
transitions has been recognized,\cite{Imada} the studies 
which pursue their 
mechanism on the basis of quantitative calculations are rarely 
found.\cite{disorder,Vollhardt,Becca,Shinaoka,Suarez,Karmakar,Liu,Maier,
Garg,Fukushima,Miyake} 
In this paper, we quantitatively study the 
FC-type Mott transitions by applying 
an orthodox variational Monte Carlo (VMC) method to an impurity Hubbard 
(IH) model\cite{RB} in partially filling. 
This model is simple but sufficient to capture the essence of correlated 
disorder. 
We make the trial wave functions as simple as possible to 
obtain a clear view of physics. 
By checking wide areas of its model parameters, we find the condition that 
FC-type Mott insulators appear and construct ground-state 
phase diagrams 
in the $U$-$V$ and \dimp-$V$ planes. 
Here, $V$ is the 
strength of impurity potential, and \dimp~is the 
density of impurity sites. 
A mechanism of the FC-type Mott transitions is considered on the basis of 
the behaviors of some physical quantities and the 
optimized variational parameters; 
it is consistent with our classical intuition. 
\par

This paper is organized as follows: 
In Sect.~\ref{sec:form}, we introduce the IH model and the VMC method we 
use in this work, referring to the preceding studies.  
In Sect.~\ref{sec:mag}, the effects of the impurity potential are 
studied in terms of sublattice magnetization.
In Sect.~\ref{sec:property}, the property of each phase 
appearing in VMC is 
studied on the basis of the electron density and 
the momentum distribution function. 
In Sect.~\ref{sec:PD}, several phase diagrams are constructed and 
discussed. 
Section~\ref{sec:sum} is devoted for summary and 
discussions. 
In Appendix\ref{sec:cuprates}, we add a supplementary explanation of the 
locations of impurities in cuprate superconductors. 
In Appendix\ref{sec:param}, we discuss the behavior of the optimized 
variational parameters, which supplements Sect.~\ref{sec:property} and 
is useful for understanding physics. 
Preliminary results and discussions in this paper were already reported 
in some of the 
proceedings.\cite{proceedings1,proceedings2,proceedings3,proceedings4} 
\par

\section{Formalism\label{sec:form}} 
In Sect.~\ref{sec:model}, we introduce the impurity Hubbard model we use, 
and refer to relevance to the problems of cuprate superconductors. 
In Sect.~\ref{sec:trial}, we explain the variational wave functions 
adopted here, and touch on the Anderson-Hubbard problem. 
In Sect.~\ref{sec:VMC}, we summarize technical aspects of the variational 
Monte Carlo method. 
\par

\begin{figure}[t]
\begin{center} 
\vskip 2mm
\hskip 0mm
\includegraphics[width=7.5cm,clip]{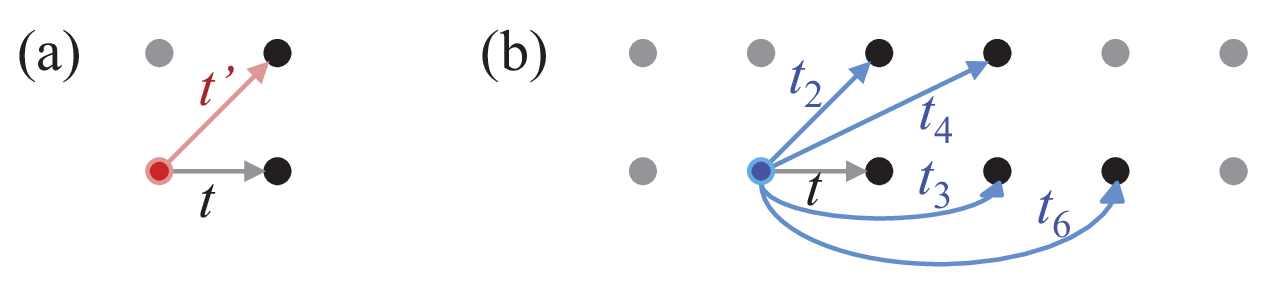} 
\end{center} 
\vskip -5mm
\caption{(Color online) 
(a)~Hopping integrals in model Hamiltonian. 
(b)~Band-adjusting (virtual hopping) parameters in band renormalization. 
}
\label{fig:BP} 
\vskip -5mm
\end{figure}
%
\subsection{Hubbard model with impurity potentials\label{sec:model}}
As a simplified model of correlated impurity problems, we study the 
repulsive Hubbard model ($U\ge 0$) with spin-independent impurity 
potential on a square lattice with diagonal hopping 
integrals: 
\begin{equation}
{\cal H}={\cal H}_{\rm Hub}+{\cal H}_{\rm imp}
        ={\cal H}_{\rm kin}+{\cal H}_U+{\cal H}_{\rm imp}, 
\label{eq:Hamil}
\end{equation}
\begin{align}
\displaystyle
{\cal H}_{\rm Hub}&=\sum_{(i,j),\sigma}t_{ij}
             \left(c^\dagger_{i\sigma}c_{j\sigma} + \mbox{H.c.}\right) 
             +U\sum_j n_{j\uparrow}n_{j\downarrow}, \quad 
\label{eq:Hub} \\
{\cal H}_{\rm imp}&=V\sum_{\ell=1}^{N_{\rm imp}}n_\ell, 
\label{eq:Himp}
\end{align} 
where 
$n_{j\sigma}=c^\dag_{j\sigma}c_{j\sigma}$, 
$n_\ell=\sum_\sigma n_{\ell\sigma}$,\cite{subsc} 
$N_{\rm imp}$ is the number of sites to which impurity 
potential $V$ is applied 
[impurity (I) sites], and $(i,j)$ indicates the pairs of 
sites $i$ and $j$. 
Here, we assume that the I sites are randomly distributed. 
In this work, we do not specify target materials, but refer to the 
parametrization of cuprate superconductors as typical doped Mott insulators. 
The hopping integral $t_{ij}$ is taken $-t$ for nearest 
neighbors ($t\ge 0$), $-t'$ for diagonal neighbors, and $0$ otherwise 
[${\cal H}_{\rm kin}={\cal H}_t+{\cal H}_{t'}$, see Fig.~\ref{fig:BP}(a)]. 
We use $t$ and the lattice spacing as the units of energy and length, 
respectively. 
For hole- (electron-)doped cuprates,\cite{Tohyama,Gooding} the values of 
$t'/t$ are roughly estimated as $-0.4$ -- $-0.1$ ($+0.3$) depending on 
the species, and those of $U/t$ are considered 
larger than those of the respective Mott-transition points 
$U_{\rm c}/t=6$ -- $8$.\cite{YOT,Drude,Tocchio} 
\par

Impurity density is defined by 
$\delta_{\rm imp}\equiv N_{\rm imp}/N_{\rm s}$. 
If a dopant atom locating next to the conduction 
layer 
provides a 
single (more than one) carrier(s) and affects only a single conduction 
site, the impurity density is equal to (less than) the carrier density: 
$\delta_{\rm imp}=\delta$ ($\delta_{\rm imp}<\delta$). 
On the other hand, if a dopant atom affects more than one 
conduction sites as in cuprate superconductors, we have 
$\delta_{\rm imp}>\delta$. 
This case is probably the most realistic. 
Regarding this point, see Appendix\ref{sec:cuprates}, in which the locations 
of impurities in typical cuprates are explained. 
To include these possibilities, we vary $\delta$ independently of \dimp. 
\par

Next, we consider aspects of $V$. 
For the hole doped case ($n<1$), since the dopant is 
negative, $V$ arising from the dopant is positive or repulsive.
For an electron-doped system ($n=1+x$, $x>0$), 
$V$ is negative in the electron picture.
In the following, however, we use the hole picture instead of the electron 
picture for the electron doped case. 
For this purpose, we use the transformation
\begin{equation}
c_{j\sigma}^\dag\rightarrow e^{{\bf Q}\cdot{\bf r}_j}~a_{j\sigma}, 
\label{eq:E-H}
\end{equation}
with ${\bf Q}=(\pi,\pi)$. 
Consequently, in the $a^\dag$ picture, the filling becomes $n=1-x$ and 
$V$ in ${\cal H}_{\rm imp}$ changes its sign. 
As a result, we study $n=1-x$, and $V>0$ for both hole-doped case and 
electron-doped case. 
The only difference is the sign of $t'$, for which 
we often use 
$-0.3t$ ($+0.3t$) for the former (latter) case as a typical value. 
In contrast, ${\cal H}_{\rm imp}$ arising from extra minus-charged 
impurities such as apical oxygen atoms in electron-doped cuprates 
(Appendix\ref{sec:cuprates}) becomes attractive ($V<0$) as long as 
$n>1$ in the $c^\dag$ picture.\cite{note-PLCCO}
\par

\begin{figure}[t]
\begin{center} 
\vskip 0mm
\hskip -1mm
\includegraphics[width=8.8cm,clip]{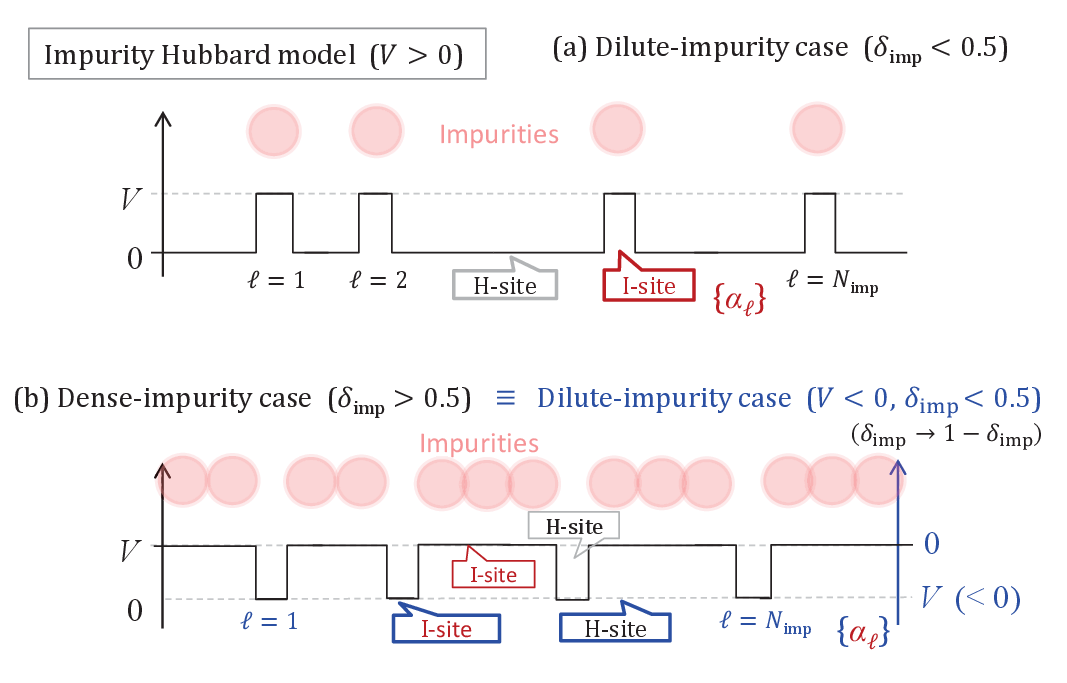} 
\end{center} 
\vskip -3mm
\caption{(Color online) 
Illustration for explaining equivalence between dense and dilute 
impurity cases. 
As an example, $V$ in ${\cal H}_{\rm imp}$ for repulsive case ($V>0$) 
in one dimension is shown; an attractive case is similarly considered. 
Shaded (pink) circles indicate the loci of impurities, 
which vary the 
potential of the immediate site from $0$ to $V$. 
Panel (a) indicates a dilute-impurity case ($\delta_{\rm imp}\lesssim 0.5$). 
``H-site" indicates a host (non-impurity) site. 
Panel (b) indicates a dense-impurity case ($\delta_{\rm imp}\gtrsim 0.5$, 
left axis), which is equivalent to ${\cal H}_{\rm imp}$ with substituting 
$1-\delta_{\rm imp}$ for $\delta_{\rm imp}$ and shifting the energy by 
$-V$ [right (blue) axis], namely, a dilute attractive case. 
Grayish (blue) letters and balloons in the lower part denote the attractive 
($V<0$) picture. 
}
\label{fig:V} 
\vskip -5mm
\end{figure}

As another aspect of $V$, note that a dense-impurity case 
($\delta_{\rm imp}\gtrsim 0.5$) with $V>0$ is equivalent to a 
dilute-impurity case ($1-\delta_{\rm imp}\lesssim 0.5$) with $-V$ ($<0$), 
as explained in Fig.~\ref{fig:V}.  
Therefore, we focus on the cases of $\delta_{\rm imp}\lesssim 0.5$. 
\par

Now, we refer to the value of $V$. 
For the structure of cuprates, the magnitude of $V$ is estimated at 
$|V|\sim 2{\rm eV}$ ($\sim U$)\cite{Vestimate} as an electrostatic energy; 
practically, $V$ can be modified owing to quantum effects. 
However, in this paper, we widely vary $V$ to grasp overall 
features of 
impurity effects. 
\par

\subsection{Many-body wave functions\label{sec:trial}}
To the impurity Hubbard Hamiltonian [Eq.~(\ref{eq:Hamil})], 
we apply a many-body variation theory, which enables us to discuss various 
aspects of Mott transitions. 
In computing variational expectation values, we use a VMC 
method\cite{VMC,YS1,Umrigar} for its virtually exact treatment of 
many-body wave functions. 
As a trial wave function, we employ a Jastrow type:\cite{Jastrow} 
\begin{equation}
\Psi={\cal P}\Phi, \qquad  {\cal P}={\cal P}_{\rm MB}{\cal P}_\theta,
\label{eq:Jastrow}
\end{equation}
where ${\cal P}$ is a projector composed of many-body part 
${\cal P}_{\rm MB}$ and single-body part ${\cal P}_\theta$, and $\Phi$ is 
a Slater-determinantal part. 
To cope with the electron correlation in disordered states, one has to 
consider the configuration of impurities besides the electron configuration.  
In the previous studies \cite{proceedings1,proceedings2}, we distinguished 
I sites and host sites (non-impurity sites, H sites) in the many-body 
projector. 
We found, however, that there are large
fluctuations in the VMC optimization, 
owing to the interference 
or redundancy among the variational parameters. 
To relieve this problem, we control the impurity effect using
a one-body projector ${\cal P}_\theta$ explained shortly. 
\par 

The many-body part is written as, 
\begin{equation}
{\cal P}_{\rm MB}=
{\cal P}_\nu {\cal P}_\sigma {\cal P}_{\rm Q}{\cal P}_{\rm G}, 
\label{eq:MB}
\end{equation}
where ${\cal P}_{\rm G}$ and ${\cal P}_Q$ are an onsite (Gutzwiller) 
factor\cite{Gutz} and a nearest-neighbor doublon-holon (D-H) binding 
factor,\cite{Kaplan,YS3} respectively.\cite{note-Proj} 
A doublon (holon) denotes a doubly occupied (empty) site. 
${\cal P}_\nu$ and ${\cal P}_\sigma$ are nearest-neighbor (namely, 
short-range) charge and diagonal spin correlators, respectively: 
\begin{align}
&{\cal P}_\nu=\eta^\nu, \qquad \quad
\nu=\sum_{\langle i,j\rangle}n_in_j, \\
&{\cal P}_\sigma=\beta^\sigma, \qquad\quad
\sigma=4\sum_{\langle i,j\rangle}S_i^zS_j^z, 
\end{align}
with $\eta$ and $\beta$ being parameters to be optimized. 
When $\eta>1$ ($\eta<1$), ${\cal P}_\nu$ enhances attractive (repulsive) 
charge correlation between nearest-neighbor sites. 
Similarly, when $\beta>1$ [$\beta<1$], ${\cal P}_\sigma$ enhances 
short-range ferromagnetic [antiferromagnetic (AF)] spin correlation. 
\par

As a one-body projector to deal with the impurity effect, we employ 
the form used by Rice and Brinkman:\cite{RB}
\begin{equation}
{\cal P}_\theta=\theta^\kappa,\qquad \quad
\kappa=\sum_{\ell,~\sigma}~n_{\ell\sigma}, 
\end{equation} 
where $\ell$ runs over I sites in an impurity configuration 
$\{{\bf r}_\ell\}$ and $\theta$ 
is a parameter. 
When $\theta>1$ ($\theta<1$), ${\cal P}_\theta$ works for practically 
lowering (enhancing) the chemical potential in I sites. 
\par 

For constructing the determinantal part $\Phi$ in Eq.~(\ref{eq:Jastrow}), 
we diagonalize the following mean-field Hamiltonian for spin $\sigma$, 
\begin{equation}
{\cal H}_{\rm MF}^{(\sigma)}={\cal H}_{\rm kin}^{\rm BR(\sigma)}
+U\sum_{j}\langle n_{j\sigma}\rangle n_{j-\sigma}
+{\cal H}_{\rm imp}^{(\sigma)}. \\
\label{eq:H-MF}
\end{equation}
The kinetic part (first term) is given as 
\begin{equation}
{\cal H}_{\rm kin}^{\rm BR (\sigma)}=-t\sum_{\langle i,j\rangle}\left( 
        c^\dagger_{i\sigma}c_{j\sigma} + \mbox{H.c.}\right)
-\sum_{(i,j)~\mu}t_\mu\left(c^\dagger_{i\sigma}c_{j\sigma} + \mbox{H.c.}\right),\label{eq:BR}
\end{equation}
where $t_\mu$ ($\mu=2, 3, 4, 6$) in the second term are the virtual hopping 
(band-adjusting) parameters, and $(i,j)$
indicates a $\mu$-th neighbor site pair, as shown in Fig.~\ref{fig:BP}(b). 
Through optimizing $t_\mu$, a band-renormalization (BR) 
effect\cite{Tocchio2,SY} up to the sixth-neighbor sites is 
taken into account.\cite{Koba-BR,bp} 
The details are the same as in Refs.~\citen{SY} and \citen{excitation}. 
The BR effect corresponds to the self-energy correction and is crucial 
especially for the AF state. 
In the second term of Eq.~(\ref{eq:H-MF}), we take account of an AF 
long-range order of the nesting vector ${\bf Q}=(\pi,\pi)$ also in the same 
manner as in the previous studies. 
The mean field is taken as
\begin{equation}
\langle n_{j\sigma}\rangle=
\frac{n}{2}+\frac{\Delta_{\rm AF}}{t}~{\rm sign}(\sigma)~e^{i{\bf Q}\cdot{\bf r}_j}, 
\end{equation}
where $\mbox{sign}(\sigma)=1$ or $-1$ according to $\sigma=\uparrow$ or
$\downarrow$. 
In the last term of Eq.~(\ref{eq:H-MF}), we use the spin-$\sigma$ part of 
the bare impurity term ${\cal H}_{\rm imp}$ [Eq.~(\ref{eq:Himp}) but without
summing up by $\sigma$] to avoid 
the redundancy of the screening effect, which is already introduced by
${\cal P}_\theta$. 
Thus, ${\cal H}_{\rm imp}^{(\sigma)}$ has no parameter. 
Through this term and ${\cal P}_\theta$, $\Psi$ becomes a wave function 
adjusted to a specific impurity configuration generated by the Hamiltonian 
${\cal H}$. 
\par

By diagonalizing ${\cal H}_{\rm MF}^{(\sigma)}$ of 
$N_{\rm s}\times N_{\rm s}$ matrices, we obtain eigenenergies 
$\varepsilon_n$ and eigenvectors $\phi_{n\sigma}$ with corresponding 
quasiparticle operators $\alpha_{n\sigma}^\dag$, which are linear 
combinations of $c_{j\sigma}^\dag$. 
Using $\alpha_{n\sigma}^\dag$, the determinantal part is constructed as
\begin{equation}
\Phi=\prod_\sigma~\prod_{n~(\varepsilon_n\le\varepsilon_{\rm F})}
\alpha_{n\sigma}^\dag |0\rangle, 
\end{equation}
where $\varepsilon_{\rm F}$ indicates the energy of the highest occupied 
level. 
\par

The entire wave function $\Psi$ [Eq.~(\ref{eq:Jastrow})]  has 11 [9] 
variational parameters for the AF [paramagnetic (PM)] state: 
$g$ (Gutzwiller), $\zeta_{\rm d}$ and $\zeta_{\rm h}$ (D-H), 
$\Delta_{\rm AF}/t$ (AF only), $\beta$ (AF only), $\eta$, $\theta$ and 
4 band parameters ($t_\mu/t$). 
$\Psi$ is reduced to the exact noninteracting ground state of ${\cal H}$ 
in Eq.~(\ref{eq:Hamil}) for $U=0$, and to the corresponding uniform 
states for $V=0$. 
For $\Delta_{\rm AF}/t\rightarrow 0$ and $\beta\rightarrow 1$, 
the AF state $\Psi_{\rm AF}={\cal P}\Phi_{\rm AF}$ ($\equiv\Psi$) 
is reduced to the PM state $\Psi_{\rm PM}={\cal P}\Phi_{\rm PM}$. 
\par

Finally, we refer to another elementary and more often used model of 
correlated disorder the Anderson-Hubbard (AH) model, in which the 
impurity part differs from the IH model [Eq.~(\ref{eq:Hamil})]. 
The impurity (disorder) part is usually written as, 
\begin{equation}
{\cal H}_{\rm imp}^{\rm (AH)}=
V\sum_{j=1}^{N_{\rm s}}\epsilon_j~n_j,  
\label{eq:AH}
\end{equation} 
instead of Eq.~(\ref{eq:Himp}). 
For $\epsilon_j$ in Eq.~(\ref{eq:AH}), most studies have used 
site-independent random numbers uniformly distributed in 
$[-1,1]$: all the sites are disordered. 
Thus, the AH model may be suitable for considerably disordered systems 
and is simple in that it has only one parameter ($V$). 
Conversely, this model has no parameter to control 
the impurity density. 
For this model, variation theories\cite{Farhoodfar,Pezzoli} were applied, 
in which similar wave functions to the present paper were used. 
In Refs.~\citen{Farhoodfar} and \citen{Pezzoli}, spatial inhomogeneity 
is incorporated in the product state 
wave functions (one-body part), whereas both onsite and intersite 
projections (many-body part) are taken to be spatially homogeneous. 
In the present paper, we use ${\cal H}_{\rm imp}$ instead of 
${\cal H}_{\rm imp}^{\rm (AH)}$ because we find that the control of the 
impurity density is important for discussing FC-type Mott transitions. 
\par

\subsection{VMC calculations\label{sec:VMC}}
We summarize the procedure of calculations. 
We first optimize $\Psi$ by minimizing the expectation value of $\cal H$ 
[Eq.~(\ref{eq:Hamil})] with a randomly chosen  
$\{{\bf r}_\ell\}$, which we write ${\cal H}_\ell$:  
\begin{equation}
E_\ell=\left<{\cal H}_\ell\right>=
\frac
{\left<\Psi\left|~{\cal H}_\ell~\right|
\Psi\right>}{\left<\Psi~|~\Psi\right>}. 
\label{eq:E}
\end{equation}
Using the optimized state $\Psi_\ell$ for $\{{\bf r}_\ell\}$, we compute 
the expectation value of a $\{{\bf r}_\ell\}$-independent operator 
${\cal O}$: 
\begin{equation}
\left<{\cal O}\right>_\ell=
\frac
{\left<\Psi_\ell\left|~{\cal O}~\right|\Psi_\ell\right>}
{\left<\Psi_\ell~|~\Psi_\ell\right>}. 
\end{equation}
Throughout these processes, $\{{\bf r}_\ell\}$ is fixed. 
This operation can be carried out using a VMC method similarly to the 
uniform cases. 
For details of the common operation, see Ref.~\citen{SY} and references 
therein. 
\par

We carry out calculations for independent 
$N_\Gamma$ impurity configurations 
($\{{\bf r}_\ell\}$'s) for a set of model parameters $\Gamma$
[$=(t'/t, U/t, V/t, \delta, \delta_{\rm imp})$]. 
In this study, we adjust $N_\Gamma$ to $4$ -- $40$ (typically $8$ -- $10$) 
according to $\Gamma$, which mainly causes the fluctuations among 
$\{{\bf r}_\ell\}$'s, as we will see later. 
In most figures, we plot the data for all $\{{\bf r}_\ell\}$'s 
simultaneously as far as the value of $E_\ell$ does not sharply deviates 
from other $E_\ell$'s.\cite{note-deviation} 
In some areas of $\Gamma$, especially, for large $\delta_{\rm imp}$ and/or 
$|V|\sim U$, the present $\Psi$ cannot be treated using VMC methods
because the fluctuations become uncontrollable.\cite{proceedings3, 
proceedings4} 
In such cases, data are lacking in some of the following figures. 
We will reconsider this problem later. 
\par

In minimizing $E_\ell$, we optimize each variational parameter more than 
$100$ (typically 160) times. 
In all VMC processes, we use 20,000 samples, the statistical errors 
of which are sufficiently smaller than the fluctuation owing to 
$\{{\bf r}_\ell\}$. 
We use finite-size systems with $N_{\rm s}=L\times L$ sites 
($L=10$ -- $16$)\cite{note-size} and the periodic-antiperiodic boundary 
conditions. 
Except for the neighborhood of Mott transition points, the system-size 
dependence is at least qualitatively negligible; the data for $L=10$ and 
$16$ are mainly used. 
\par

\section{FC-type Transition through Sublattice Magnetization{\label{sec:mag}}} 
To grasp FC-type Mott transitions, we study model-parameter dependence of 
several quantities. 
First, in this section, we survey how the parameter space $\Gamma$ is divided 
into various phases or areas on the basis of sublattice magnetization. 
Next, in Sect.~4.1, the electronic state in each area is studied using 
local electron densities and double occupancy. 
This analysis plausibly suggests the mechanism of FC-type Mott transition. 
In Sect.~4.2, the features of conductivity (conducting or Mott insulating 
etc.) in each state are elucidated by means of the (dis)appearance of Fermi 
surface in momentum distribution function. 
\par

A key quantity to distinguish a variety of phases is the sublattice 
magnetization, an order parameter of the AF order: 
\begin{equation}
m=\frac{2}{N_{\rm s}} 
\biggl|\sum_j e^{i{\bf Q}\cdot{\bf r}_j} \langle S_j^z \rangle \biggr|. 
\label{eq:mag}
\end{equation}
In this definition, $m=1$ for the N\'eel (full-moment) state. 
In this section, we study the effects of impurity potential from 
model-parameter dependence of $m$. 
\par 

Before discussing the results, we summarize relevant properties of 
the uniform AF state ($\Psi_{\rm AF}$ for $V=0$).\cite{SY}
i)~At half filling ($\delta=0$), $\Psi_{\rm AF}$ for $U>U_{\rm AF}$ is 
an AF insulator described basically by the AF Heisenberg model, 
irrespective of $t'/t$. 
ii)~For $0<\delta\lesssim 0.2$, $\Psi_{\rm AF}$ becomes a metallic AF state 
with pocket Fermi surfaces (FS's) for $U>U_{\rm AF}\sim 4t$, 
irrespective of $t'/t$. 
iii)~The loci of the pocket FS's are different according to 
$t'/t$, namely, around $(\pi,0)$ and equivalent points for 
$t'>t'_{\rm L}$ (type-I AF) and around $(\pi/2,\pi/2$) 
and equivalent points for 
$t'<t'_{\rm L}$ (type-II AF), with $t'_{\rm L}/t\sim -0.05$. 
Note that the uniform AF state is always insulating (metallic) at (off) 
half filling. 
\par

\subsection{Dependence on $U/t$ and $V/t$\label{sec:UV-dep}}
\begin{figure}[t]
\hskip -1mm
\includegraphics[width=8.1cm]{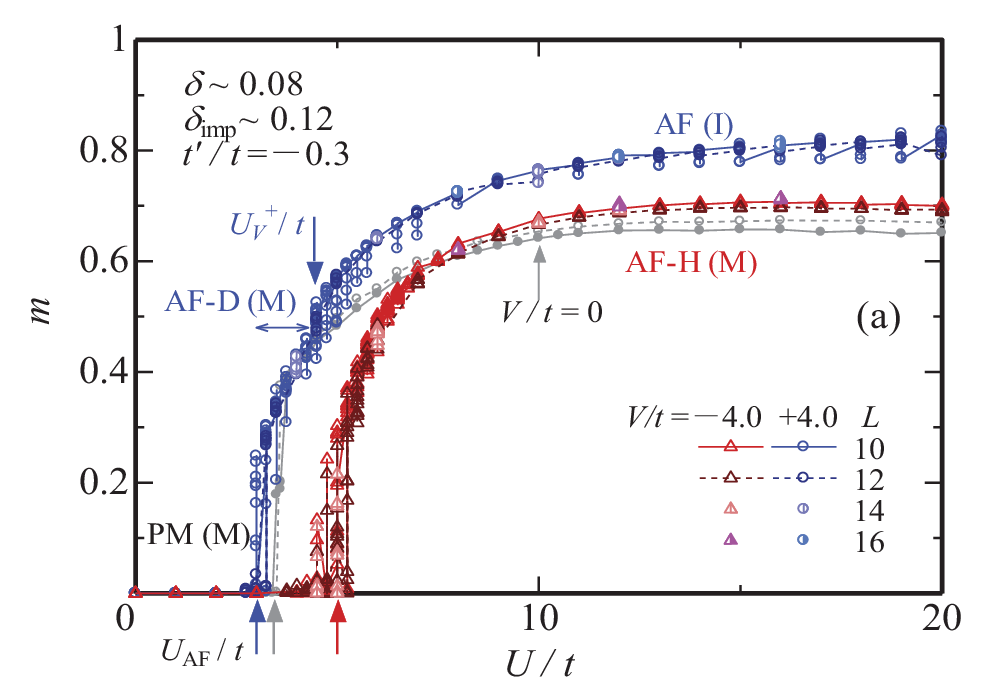} 
\vskip -2mm
\includegraphics[width=8.05cm]{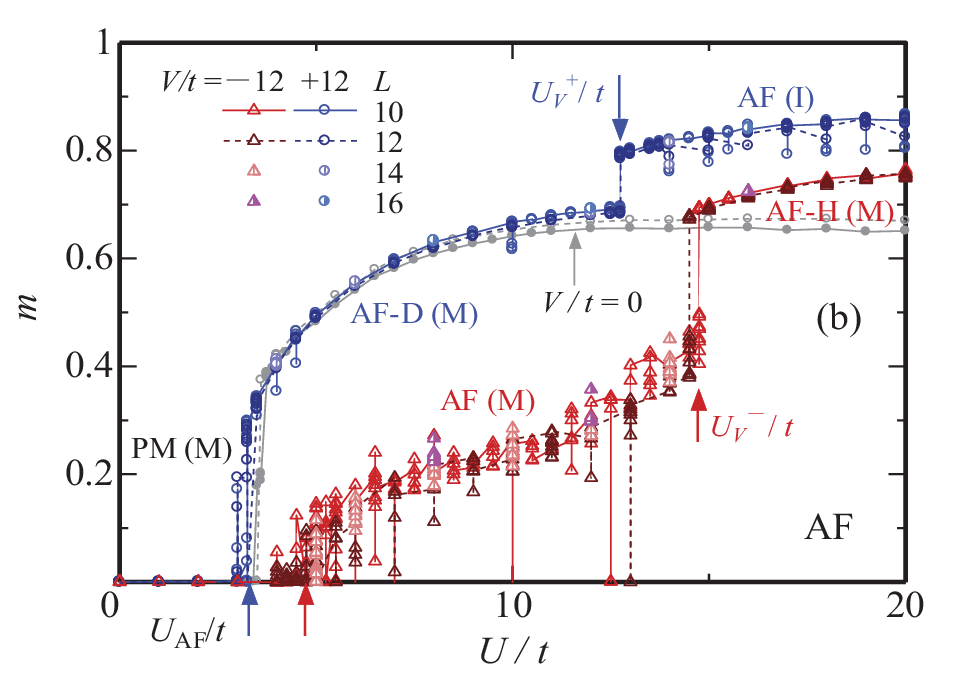} 
\vskip -2 mm
\caption{(Color online) 
$U/t$ dependence of sublattice magnetization of the AF state for 
(a) $V/t=\pm 4$ and (b) $V/t=\pm 12$. 
The other model parameters are fixed as shown in (a). 
The data for $L=10$ -- $16$ are simultaneously plotted. 
The AF transition points ($U_{\rm AF}/t$) are indicated by arrows on the 
horizontal axis. 
Other transition points ($U_V^\pm/t$) are also indicated by arrows; 
no such transition appears for $V/t=-4$ [cf.~Fig.~\ref{fig:PD-u12-a03}(c)]. 
For comparison, data of a uniform (pure) case ($V=0$)\cite{SY} 
are shown in gray [solid (open) symbols indicate $L=12$ ($L=10$)] 
in both panels.
The phase in each area is indicated as an abbreviation [e.g. AF(I)], 
which we will explain later (cf.~Table \ref{table:phase}).
}
\vskip -4 mm
\label{fig:m-L-JPSJ}
\end{figure}

Let us start with $U/t$ dependence of $m$ in the presence 
of impurities.
In Fig.~\ref{fig:m-L-JPSJ}, the results for 
$V/t=0,\pm 4,\pm12$ are plotted 
with the other model parameters fixed: $t'/t=-0.3$ and 
$\delta_{\rm imp}/\delta=1.5~(>1)$.
In the uniform case ($V=0$, gray), an AF order appears at the AF transition 
point $U_{\rm AF}/t\sim 3.5$, and $m$ smoothly increases without anomalous 
behavior as $U/t$ increases, and decreases very slowly for $U/t\gtrsim 12$.
When a weak attractive potential (e.g.~$V/t=-4$) is applied 
[Fig.~\ref{fig:m-L-JPSJ}(a)], $m$ remains smooth although $U_{\rm AF}/t$ 
shifts to $\sim 5$. 
On the other hand, when a weak repulsive potential (e.g.~$V/t=+4$) is 
applied, $m$ exhibits an anomaly or rapid (but inconspicuous) increase at 
$U=U_V^+$ ($\sim 4t$). 
It indicates that some transition arises at $U_V^+/t$. 
Plotted in Fig.~\ref{fig:m-L-JPSJ}(b) are similar data for relatively large 
$|V|$ ($V/t=\pm 12$). 
For $V/t=+12$, the value of $U_V^+/t$ greatly increases (at $\sim 12.75$) 
and the jump at $U_V^+/t$ becomes clearer. 
In addition, an anomaly also appears for $V/t=-12$ at 
$U=U_V^-$ ($\sim 14.5t$). 
For $U<U_V^-$, $m$ is greatly suppressed and the fluctuation among 
impurity configurations comes to outstand.\cite{note-fluc} 
Note that the AF order ($m$) tends to be enhanced by impurities for 
large $U/t$, especially, in repulsive cases ($V>0$). 
\par

\begin{figure}[t]
\vskip 2mm
\hspace{2mm}
\includegraphics[width=8.2cm]{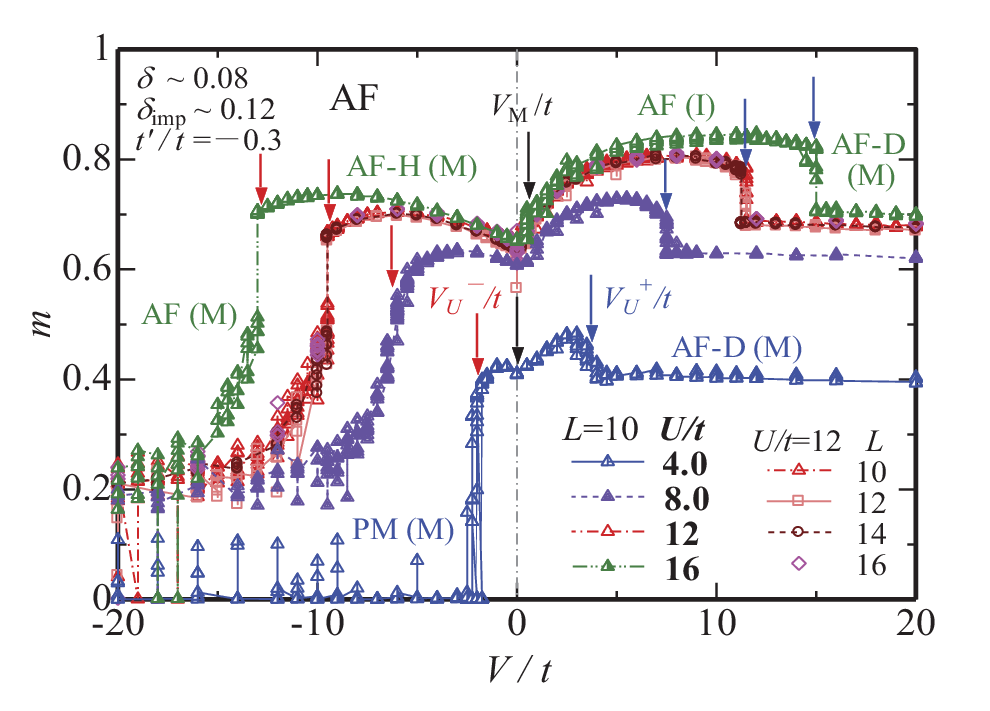} 
\vskip -4mm
\caption{(Color online) 
$V/t$ dependence of sublattice magnetization for four values of $U/t$ 
($L=10$). 
For $U/t=12$, data for $L=10$ - $16$ are simultaneously plotted, exhibiting
small system-size dependence. 
The other parameters are fixed as shown. 
The anomalies corresponding to $V_U^-$, $V_U^+$ and $V_{\rm M}$ are 
indicated by pale (red), deep (blue), and black arrows, respectively.
}
\label{fig:m-del_i-comp}
\vskip -5mm
\end{figure}

\begin{table}
\caption{
Ranges of six domains (phases) appearing in Figs.~\ref{fig:m-L-JPSJ} 
and \ref{fig:m-del_i-comp} in $U/t$ and $V/t$ axes. 
The abbreviations of the domains (phases) in the first column will be 
explained later. 
Since the two PM(M) phases (for $V\gtrless 0$) with $*$ below are found 
qualitatively identical, there are five phases arising. 
}
\label{table:phase}
\begin{center}
\begin{tabular}{l|l|l}
\hline
Phases & Range of $U/t$ in Fig.~\ref{fig:m-L-JPSJ} & 
         Range of $V/t$ in Fig.~\ref{fig:m-del_i-comp}  \\ 
\hline
\addlinespace[0.5mm]
AF (I) & $U>U_V^+$~ ($V/t=4$, $12$) & 
         $V_{\rm M}<V<V_U^+$      \\[1mm]
AF-D (M) & $U_{\rm AF}<U<U_V^+$~ ($V/t=4$, $12$) & $V>V_U^+$     \\[1mm]
PM (M)~$^*$ & $U<U_{\rm AF}$~ ($V/t=4$, $12$) & Not corresponding  \\[1mm]
AF-H (M) &$U>U_{\rm AF}$ ($V/t=-4$)~ and 
         & $V_U^-<V<V_{\rm M}$    \\
         & $U>U_V^-$ ($V/t=-12$)  \\[1mm]
AF (M) & $U_{\rm AF}<U<U_V^-$~ ($V/t=-12$)  
       & $V<V_U^-$~ ($U/t\ge 8$)     \\[1mm]
PM (M)~$^*$ & $U<U_{\rm AF}$~ ($V/t=-4$, $-12$) 
       & $V<V_U^-$~ ($U/t=4$)     \\[1mm]
\hline
\end{tabular}
\end{center}
\vskip -7mm
\label{table:phase}
\end{table}
In Fig.~\ref{fig:m-del_i-comp}, we show $V/t$ dependence of $m$ with 
$t'/t=-0.3$, $\delta_{\rm imp}/\delta=1.5$, and 
$U/t$ fixed at $4$, $8$, $12$ and $16$. 
For $V>0$, $m$ increases rapidly at first as $V/t$ increases. 
Then, $m$ comes to slowly increase and somewhat 
decreases before a discontinuous drop at $V=V_U^+$. 
This discontinuity corresponds to that at $U=U_V^+$ in Fig.~\ref{fig:m-L-JPSJ}. For $V>V_U^+$, $m$ is almost constant (very slowly decreasing). 
Such behavior is qualitatively independent of the value of $U/t$. 
For $V/t<0$, $m$ smoothly increases at first as $|V|/t$ increases and 
slowly decreases before a discontinuous or abrupt 
drop at $V=V_U^-$. 
For $U/t=4$, $m$ vanishes for 
$\left|V\right|>|V_U^-|\sim \left|-2.0t\right|$; 
this behavior 
accords with being $U_{\rm AF}/t\sim 5.0$, namely, $U<U_{\rm AF}$ both 
for $V/t=-4$ and $-12$ as shown in Fig.~\ref{fig:m-L-JPSJ}. 
For $|V|>|V_U^-|$ and $U/t\ge 8$, $m$ approaches a small value as $|V|$ 
increases with enhanced fluctuation among impurity 
configurations.\cite{note-fluc} 
This behavior corresponds to that in $U_{\rm AF}<U<U_V^-$ for $V/t=-12$ 
in Fig.~\ref{fig:m-L-JPSJ}(b).
\par

It is important for later discussions that $|V_U^\pm/t|$ increases almost 
in proportion to $U/t$, that is, $V_U^\pm\sim \pm U$. 
In addition to the anomalies at $V_U^\pm$, we find, 
in Fig.~\ref{fig:m-del_i-comp}, anomalies at $V_{\rm M}$ 
($\ge 0$) near $V=0$. 
The value of $V_{\rm M}/t$ varies only slightly with $U/t$, in contrast to 
$V_U^\pm/t$. 
Thus, when $V/t$ is varied, the state undergoes abrupt changes at 
$V_U^\pm/t$ and $V_{\rm M}/t$, and resultantly the whole range of $V/t$ is 
divided into four domains, 
AF(M) for $V<V_U^-$, AF-H(M) for $V_U^-<V<V_{\rm M}$, AF(I) for 
$V_{\rm M}<V<V_U^+$, and AF-D(M) for $V>V_U^+$, 
as shown in Fig.~\ref{fig:m-del_i-comp}. 
Note that for $U/t=4$, we have PM(M) for $V<V_U^-$ 
instead of AF(M). 
In Table \ref{table:phase}, we summarize how these domains range in $U/t$ 
and $V/t$ axes. 
See Fig.~\ref{fig:m-L-JPSJ} as a function of $U/t$. 
We will study the properties of each domain
later in Sect.~\ref{sec:nk}, and phase diagrams will be shown 
in Sect.~\ref{sec:PD}. 
This feature of domains does not change if we vary 
$\delta_{\rm imp}/\delta$ ($>1$) and/or $t'/t$ to some extent. 
\par

\subsection{Effect of carrier density\label{sec:delta}}
\begin{figure}[t]
\includegraphics[width=8.3cm]{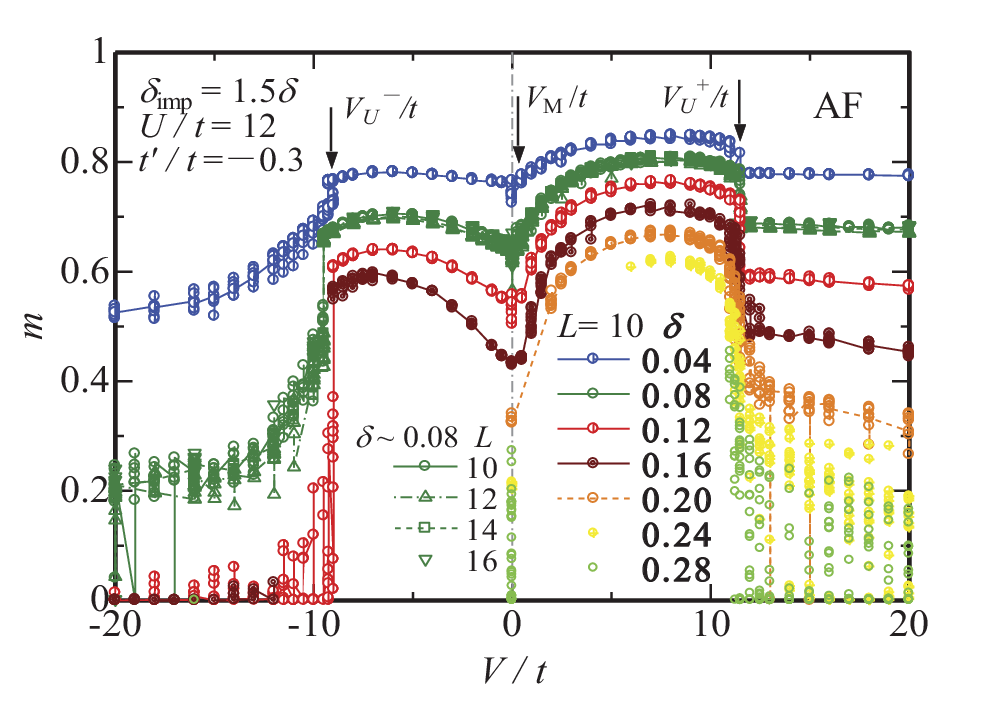} 
\vskip -4mm
\caption{(Color online) 
$V/t$ dependence of sublattice magnetization for several values of doping 
rate $\delta$; the ratio $\delta_{\rm imp}/\delta$, $U/t $, $t'/t$, and $L$ 
are fixed as shown. 
As an exception, for $\delta\sim 0.08$, data of four values of $L$ are 
simultaneously plotted. 
The three anomalies are indicated by arrows. 
Data points in the range where $\Psi$ [Eq.~(\ref{eq:Jastrow})] is 
untreatable (for large $\delta$) are left blank. 
}
\label{fig:m-del-comp} 
\end{figure}
Figure \ref{fig:m-del-comp} shows $V/t$ dependence of $m$ 
when $\delta$ is varied with the other parameters fixed ($t'/t=-0.3$, 
$U/t=12$, $\delta_{\rm imp}/\delta\sim 1.5$).\cite{note-hf} 
The four domains discussed in Sect.~\ref{sec:UV-dep} are found 
for any $\delta$. 
$m$ monotonically decreases as $\delta$ increases 
for any value of $V/t$; 
$m$ finally vanishes and 
the state becomes PM at $\delta$ [$\equiv\delta^{(\rm c)}]\sim 0.12$ ($0.28$) 
for $V<V_U^-$ ($V>V_U^+$).\cite{note-midV,note-perc} 
As $\delta$ approaches $\delta^{(\rm c)}$, the fluctuation of $m$ 
becomes large, because $E/t$ becomes a gentle function of 
$m$ as $m$ approaches zero. 
Such behavior is already seen in the uniform cases ($V=0$). 
Note that the anomalies at $V_U^\pm$ and $V_{\rm M}$ are clear and 
the values of $V_U^\pm/t$ vary only slightly as $\delta$ varies, in 
contrast to the marked changes as $U/t$ varies as
shown in Fig.~\ref{fig:m-del_i-comp}. 
These features are qualitatively unchanged, if the model parameters 
$U/t$, $\delta_{\rm imp}$ ($\delta_{\rm imp}/\delta>1$) and $t'/t$ 
are not excessively varied. 
\par

\subsection{Effect of impurity density\label{sec:dimp}}
\begin{figure}[t] 
\vskip 0mm
\includegraphics[width=8.0cm]{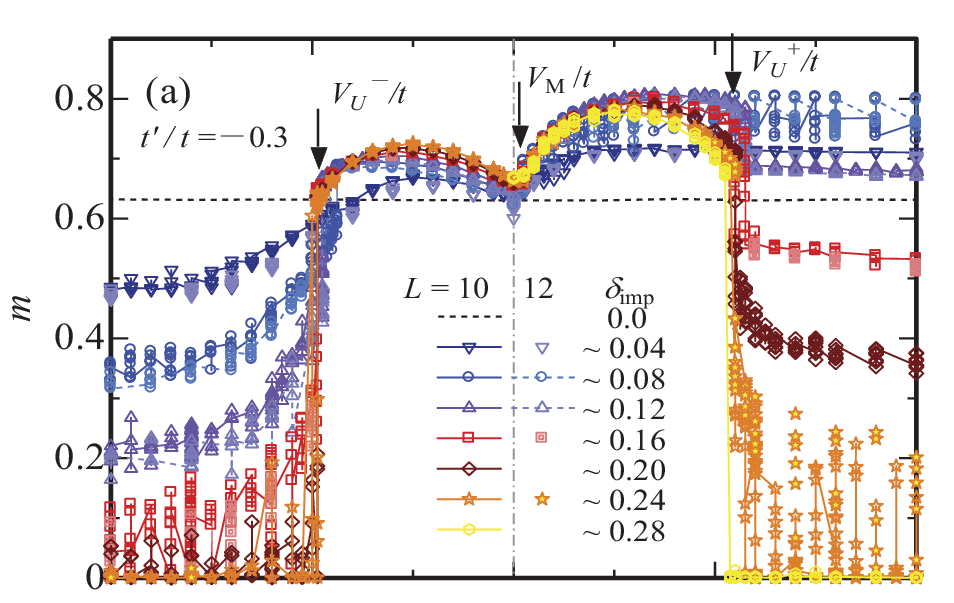} 
\vskip -1mm
\includegraphics[width=8.1cm]{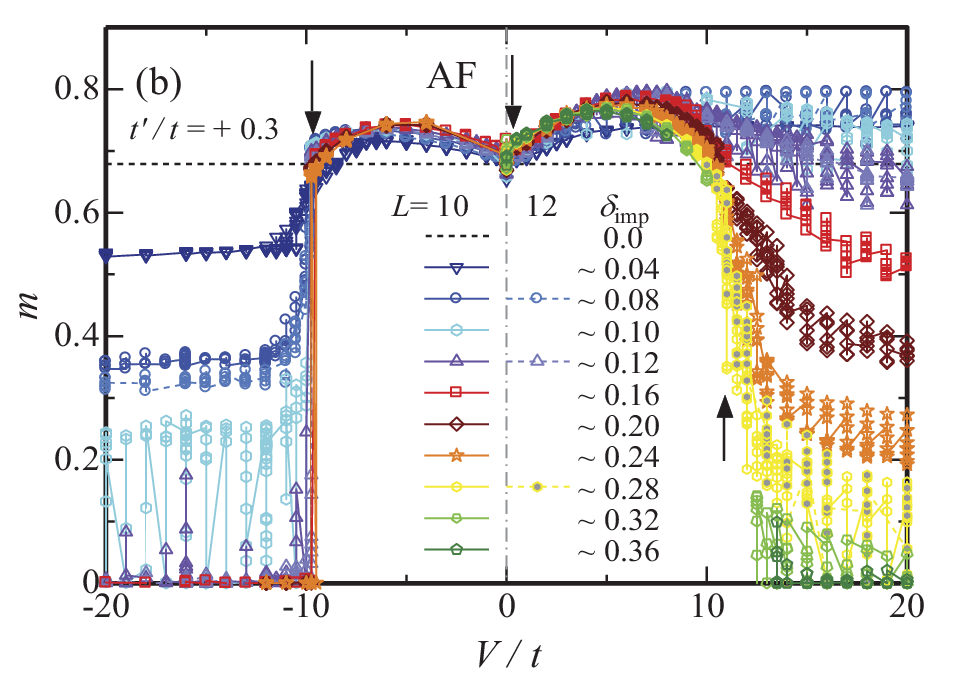} 
\vskip -2.1 mm
\caption{(Color online) 
Evolution of $V/t$ dependence of sublattice magnetization as 
$\delta_{\rm imp}$ varies for (a) $t'/t=-0.3$ and (b) $t'/t=+0.3$. 
In both panels, the values of $U/t$ ($=12$) and $\delta$ ($\sim 0.08$) 
are fixed. 
The value of the uniform case ($\delta_{\rm imp}=0$) is shown by a dotted 
line.
The anomalies at $V_U^\pm$ and $V_{\rm M}$ are indicated by arrows. 
The data of $\delta_{\rm imp}\ge 0.28$ for $V/t<0$ are omitted, because 
they behave similarly to those of $\delta_{\rm imp}=0.24$. 
}
\vskip -6mm
\label{fig:m-delimp}
\end{figure}
In Fig.~\ref{fig:m-delimp}(a), $V/t$ dependence of $m$ is shown for 
several values of $\delta_{\rm imp}$ with the other parameters fixed: 
$U/t=12$, $\delta\sim 0.08$, and $t'/t=-0.3$. 
The behavior of $m$ is similar to that 
in Fig.~\ref{fig:m-del-comp} [\dimp$/\delta=1.5$ ($>1$)] 
for \dimp$/\delta>1$. 
However, we notice for 
\dimp$/\delta\le 1$ that $m$ is almost 
constant for $V/t\gtrsim 4$ and there are no anomalies at 
$V_U^+/t$. 
The anomaly at $V_U^-/t$ also vanishes for \dimp$/\delta<1$, 
but appears for \dimp$/\delta=1$. 
On the other hand, for $\delta_{\rm imp}/\delta>1$, the anomalies at 
$V=V_U^\pm$ appear, as discussed in Sect.~\ref{sec:UV-dep} 
[Fig.~\ref{fig:m-del-comp}]. 
As we will see in Sect.~\ref{sec:property}, features of 
the state become quite different according to the cases with 
(i)~\dimp$/\delta<1$, (ii)~\dimp$/\delta=1$, and (iii)~\dimp$/\delta>1$. 
\par

\begin{figure}[t] 
\vskip 0mm
\begin{center}
\includegraphics[width=7.5cm]{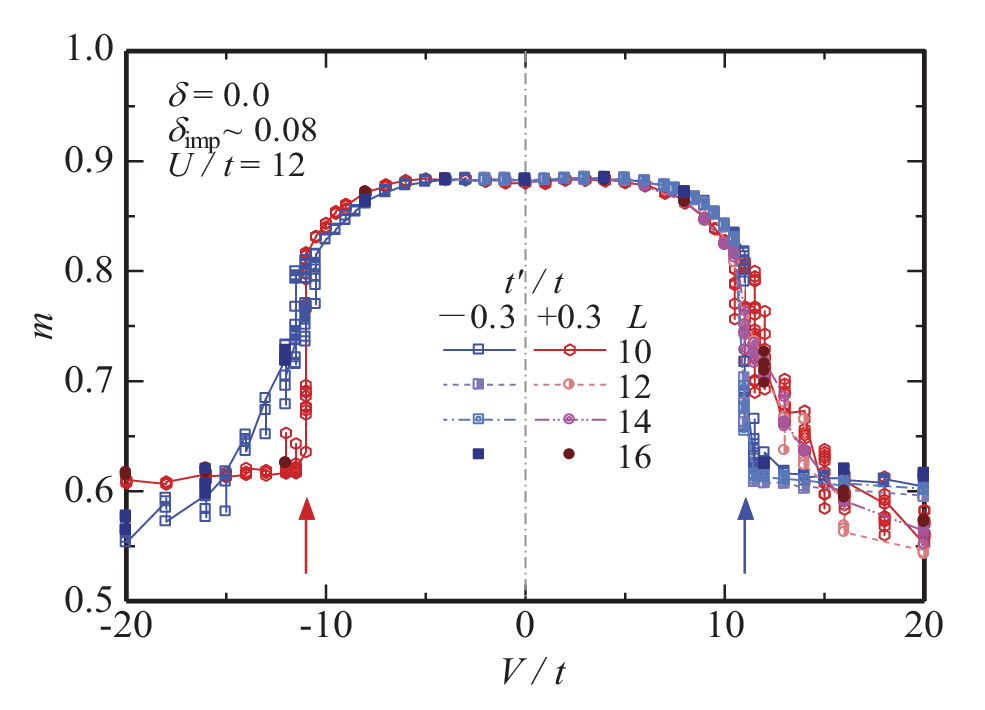} 
\vskip -2 mm
\caption{(Color online) 
Comparison of $V/t$ dependence of sublattice magnetization at half filling 
between the cases with $t'/t=-0.3$ and $t'/t=+0.3$. 
The anomalies owing to $V_U^+$ for $t'/t=-0.3$ [squares (blue)] and $V_U^-$ 
for $t'/t=+0.3$ [circles (red)] are indicated by arrows. 
The relation $m(V,t')=m(-V,-t')$ holds. 
}
\vskip -5mm
\label{fig:m-hf-L}
\end{center}
\end{figure}
Figure \ref{fig:m-delimp}(b) gives $m$ for $t'/t=+0.3$. 
The values of $V_U^\pm/t$ and $V_{\rm M}/t$ are almost the same as those 
for $t'/t=-0.3$.\cite{note-alpha0}
Comparing Figs.~\ref{fig:m-delimp}(a) and \ref{fig:m-delimp}(b), we notice 
that the behavior is similar as a whole but the boundary values of the 
AF-PM transition $\delta_{\rm imp}^{({\rm c})}$ are considerably different: 
for $V<V_U^-$, $\delta_{\rm imp}^{({\rm c})}\sim 0.20$ ($0.12$) for 
$t'/t=-0.3$ ($+0.3$), whereas 
for $V>V_U^+$, $\delta_{\rm imp}^{({\rm c})}\sim 0.26$ ($0.36$) for 
$t'/t=-0.3$ ($+0.3$), exhibiting reverse behaviors. 
We will take up this point later again.  
\par

Let us mention here the case of $\delta=0$. 
As summarized in Table~1 in Ref.~\citen{proceedings3}, a kind of 
electron-hole symmetry exists at half filling ($\delta=0$); for instance, 
the relation $m(V,-t')=m(-V, t')$ holds through a unitary transformation 
${\cal U}$: 
\begin{equation}
{\cal U}^{-1}c_{j\sigma}^\dag{\cal U}~\rightarrow~
e^{i{\bf Q}\cdot{\bf r}_j}\tilde{c}_{j\sigma}. 
\label{eq:unitary}
\end{equation}
As shown in Fig.~\ref{fig:m-hf-L}, this is actually 
confirmed using VMC. 
For the combination of $V$ and $t'$ satisfying $V\cdot t'<0$, the transition 
at $V_U^\pm/t$ becomes sharp (arrows in Fig.~\ref{fig:m-hf-L}). 
In contrast, in the counter cases ($V\cdot t'>0$), the transition becomes 
gentle. 
Although this symmetry is broken for $\delta\ne 0$, the tendency at 
half filling remains as shown in Fig.~\ref{fig:m-delimp}. 
For instance, the anomalous variation at $V_U^-$ for $t'/t=+0.3$ is 
steeper than that 
at $V_U^+$ for $t'/t=+0.3$ and also that at $V_U^-$ for $t'/t=-0.3$ 
[Fig.~\ref{fig:m-delimp}(a)]. 
\par

\subsection{Effect of $t'/t$\label{sec:aniso}}
%
\begin{figure}[t]
\includegraphics[width=8.3cm]{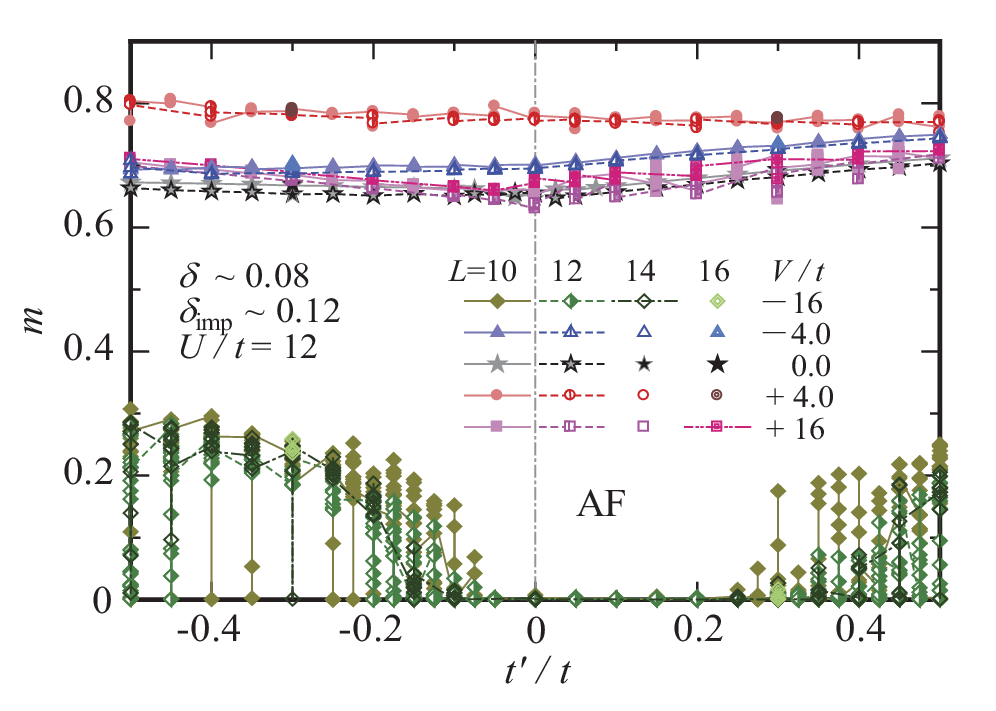} 
\vskip -5mm
\caption{(Color online) 
$t'/t$ dependence of sublattice magnetization for five values of $V/t$. 
The other model parameters are fixed as shown.
}
\label{fig:m-alpha}
\vskip -5mm
\end{figure}
%
Figure \ref{fig:m-alpha} shows $m$ versus $t'/t$ for several values of 
$V/t$ with other parameters fixed: $U/t=12$, $\delta=0.08$, 
$\delta_{\rm imp}/\delta=1.5$. 
For $V>V_U^-$ ($\sim -9.5t$), $m$ depends on $t'/t$ only slightly. 
For $V<V_U^-$ (for example $V/t=-16$), $m$ is suppressed and the 
fluctuation is enhanced, as seen in Fig.~\ref{fig:m-delimp}, 
on account of the proximity to the AF-PM transition. 
Actually, the state becomes PM for 
$-0.1\lesssim t'/t\lesssim0.35$.\cite{note-case-equal} 
In any case, $t'/t$ dependence is weak in general. 
This feature is basically unchanging for different model parameters. 
\par

\section{Electronic States in Domains{\label{sec:property}}} 
As found in the previous section, the features of the 
state differ for the cases with 
(i)~$\delta_{\rm imp}/\delta<1$, (ii)~$\delta_{\rm imp}/\delta=1$, and 
(iii)~$\delta_{\rm imp}/\delta>1$. 
In each range, the phase of the system evolves as $V/t$ varies. 
In this section, we clarify the features of the state in each range 
using electron densities (Sect.~\ref{sec:density}) 
and momentum distribution function (Sect.~\ref{sec:nk}).
The same points are discussed in view of the optimized 
variational parameters in Appendix\ref{sec:param}. 
\par

\subsection{Electron densities\label{sec:density}}
\begin{figure}[t] 
\begin{center}
\vskip 0mm
\includegraphics[width=8.1cm]{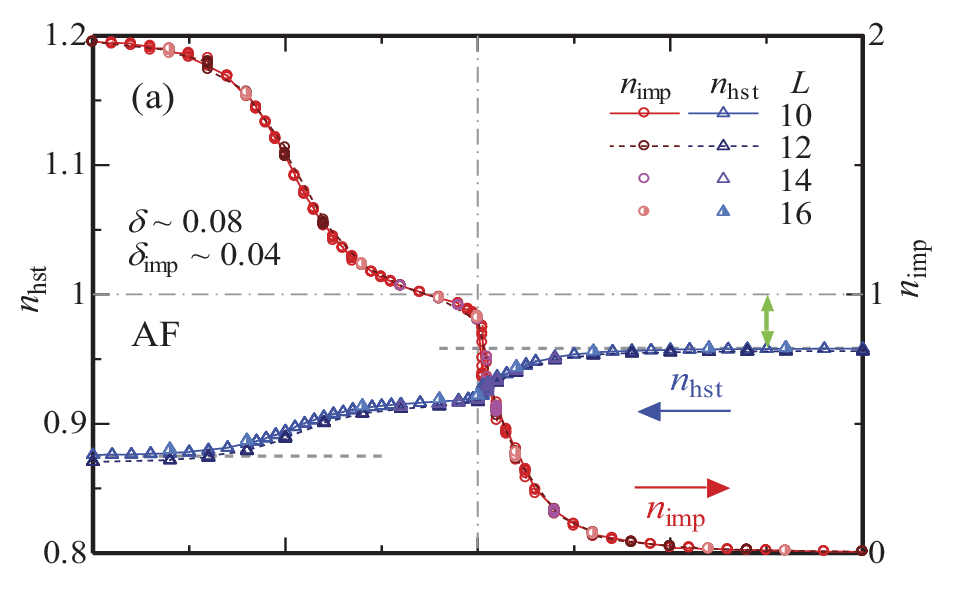} 
\vskip -3.5mm
\includegraphics[width=8.0cm]{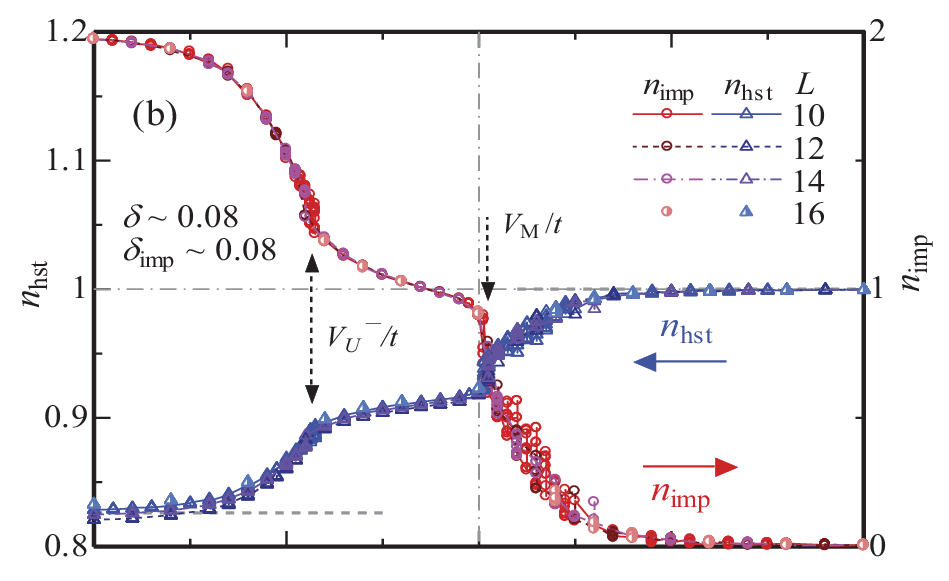} 
\vskip -2.5mm
\hskip 0.7 mm
\includegraphics[width=8.1cm]{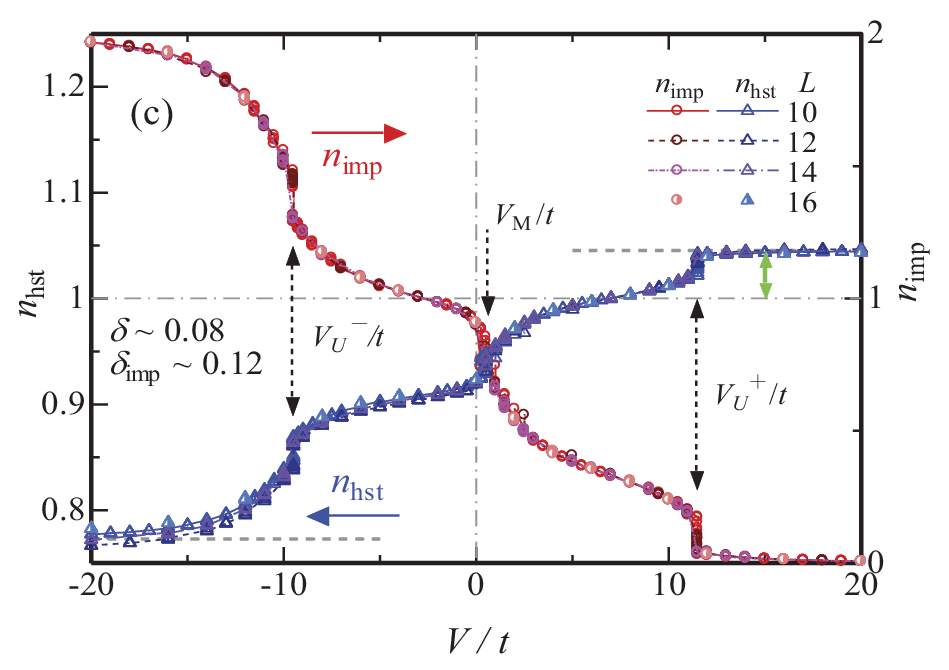} 
\vskip -2.5mm
\caption{(Color online) 
Average electron densities on H sites [triangle (blue), left axis] and 
on I sites [circle (red), right axis] versus $V/t$ for the cases of 
(i) $\delta_{\rm imp}<\delta$ in (a), 
(ii) $\delta_{\rm imp}=\delta$ in (b), and 
(iii) $\delta_{\rm imp}>\delta$ in (c). 
In all panels, parameters except $\delta_{\rm imp}$ are fixed at 
$\delta\sim 0.08$, $U/t=12$, and $t'/t=-0.3$. 
The anomalies arising in (b) and (c) are indicated by dashed arrows. 
The limiting values of $n_{\rm hst}$ for 
$V/t=\pm\infty$\cite{{note-fluc}} 
for $L=10$ are shown with 
additional gray dashed lines. 
In (a) and (c), the part of carriers are denoted by two-way solid 
(green) arrows. 
}
\label{fig:density}
\end{center}
\vskip -8 mm
\end{figure}
First, we study 
the average electron densities on I sites ($n_{\rm imp}$) 
and on H sites ($n_{\rm hst}$) calculated by 
\begin{align} 
&n_{\rm imp}=\displaystyle\frac{1}{N_{\rm imp}}
\sum_{\ell=1}^{N_{\rm imp}}\sum_\sigma\langle n_{\ell\sigma}\rangle, 
\label{eq:n-imp}
\\
&n_{\rm hst}=\frac{N-N_{\rm imp}n_{\rm imp}}{N_{\rm s}-N_{\rm imp}}, 
\label{eq:n-hst}
\end{align}
which are useful for grasping the physics of FC-type Mott transitions. 
Because currents flow mainly through H sites for 
$\delta_{\rm imp}<\delta_{\rm perc}\sim 0.407$ 
(percolation threshold),\cite{proceedings4,note-itin} 
we should note that $n_{\rm hst}$ should be equal to $1$ for the 
formation of a Mott insulator. 
Figure~\ref{fig:density} shows typical behavior of $n_{\rm imp}$ and 
$n_{\rm hst}$ versus $V/t$ in the three cases of 
$\delta_{\rm imp}/\delta$ [(i)--(iii)] with the other parameters fixed. 
The behaviors of $n_{\rm imp}$ roughly 
resemble one another, while the conditions of being $n_{\rm hst}=1$ 
markedly contrast. 
In the following, we will discuss each case. 
\par

\begin{figure}[t]
\begin{center}
\includegraphics[width=7.7cm]{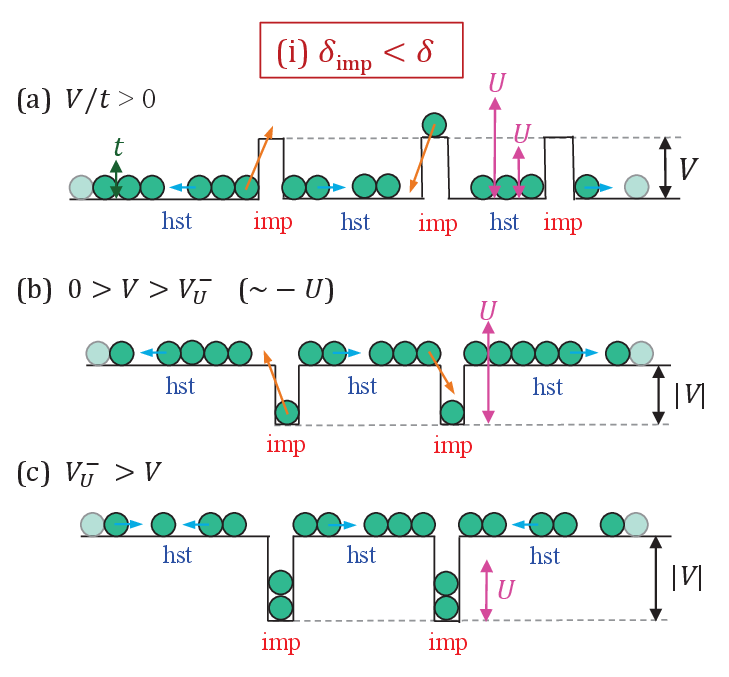}
\vskip -3 mm
\caption{(Color online) 
Typical electron configurations in the case (i) are 
schematically drawn 
for the three ranges of $V/t$: (a) $V/t>0$, (b) $0>V>V_U^-$, and 
(c) $V_U^->V$. 
The condition $U\gg t$ is assumed. 
The vertical direction represents potential energy. 
Labels ``imp" (red) [``hst" (blue)] indicate I [areas of H] sites. 
Relative magnitude of $t$, $U$ and $V$ are indicated by two-way arrows. 
Tilted (orange) [short horizontal (light blue)] arrows show the hoppings 
of energy $\sim |V|$ [$\sim t$]. 
Although not drawn, hoppings that create and annihilate doublon-holon 
pairs of small energy $\sim 2t^2/U$ exist. 
The features for $V/t<0$ [(b) and (c)] are basically common to cases (ii) 
and (iii).
}
\label{fig:schematic-1}
\end{center}
\vskip -3 mm
\end{figure}
For the case (i) $\delta_{\rm imp}<\delta$ and $V>0$ 
[Fig.~\ref{fig:density}(a)], electrons tend to avoid 
sitting on I 
sites as $V/t$ increases; 
although $n_{\rm imp}$ is finite for small $V/t$ to earn kinetic 
energy, $n_{\rm imp}$ vanishes for large $V/t$. 
Because empty sites (holons) necessarily exist in H sites 
[$N<N_{\rm hst}(\equiv N_{\rm s}-N_{\rm imp})$], 
$n_{\rm hst}<1$, conduction 
owing to holons is possible regardless of the value $V/U$ 
($>1$ or $<1$).
The hole-carrier density in H sites for $V/t\rightarrow\infty$ is 
$1-N/(N_{\rm s}-N_{\rm imp})$ as indicated 
by a green two-way arrow in Fig.~\ref{fig:density}(a). 
No anomaly occurs at $V\sim U$. 
As for $V/t\sim 0$, $n_{\rm hst}$ and, especially, $n_{\rm imp}$ exhibit 
rapid changes similarly to $m$ in 
Fig.~\ref{fig:m-delimp}(a). 
However, the phase is identical for any values of $V/t$ 
and $U>U_{\rm AF}$, as we see later. 
Typical electron configurations in this case are shown in 
Fig.~\ref{fig:schematic-1}(a). 
\par

For the case (i) $\delta_{\rm imp}<\delta$ and $V<0$, 
$n_{\rm imp}$ evolves by two steps, namely $n_{\rm imp}$ 
is somewhat stationary around $n_{\rm imp}=1$ and $2$ (fully occupied 
for $V/t\rightarrow-\infty$) as seen in Fig.~\ref{fig:density}(a).
This means that I sites tend to be occupied by a single electron 
for $|V|<U$ and 
doubly occupied for $|V|>U$ as illustrated in Figs.~\ref{fig:schematic-1}(b) 
and \ref{fig:schematic-1}(c), respectively. 
The two regimes ($V>-U$ and $V<-U$) look smoothly connected 
without anomalies near $V\sim -U$, where the optimized 
parameters are also smooth (not shown). 
In both regimes, H sites have holons that contribute to the 
conduction. 
Thus, the state is always conductive in the case (i). 
We will check this point using momentum distribution in Sect.~\ref{sec:nk}.
\par

\begin{figure}[t]
\begin{center}
\hskip -2mm
\includegraphics[width=8.0cm]{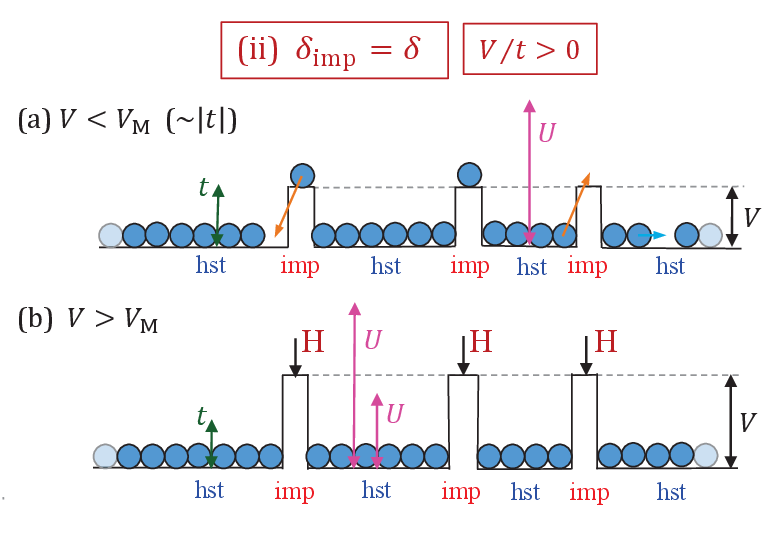}
\vskip -2 mm
\caption{(Color online) 
Schematic figures similar to Fig.~\ref{fig:schematic-1} for the case (ii) 
and $V/t>0$: (a) $V<V_{\rm M}$, (b) $V>V_{\rm M}$. 
Most notations are common to Fig.~\ref{fig:schematic-1}. 
In (b), it is emphasized using (black) arrows that all holons (H) are 
localized on I sites. 
For $V/t<0$, refer to Figs.~\ref{fig:schematic-1}(b) and 
\ref{fig:schematic-1}(c). 
}
\label{fig:schematic-2}
\end{center}
\vskip -5 mm
\end{figure}
In the case (ii) $\delta_{\rm imp}=\delta$ 
[Figs.~\ref{fig:density}(b) 
and \ref{fig:schematic-2}], the properties anomalously change at 
$V=V_{\rm M}$ ($\sim t$). 
For $0<V<V_{\rm M}$, hopping between I sites and H sites is 
allowed like in the uniform case.\cite{note-V0} 
This is illustrated by tilted (orange) arrows 
in Fig.~\ref{fig:schematic-2}(a).
On the other hand,
for $V>V_{\rm M}$, such hopping is rapidly suppressed as $V/t$ 
increases, and I sites are almost occupied by holons, 
i.e., $n_{\rm hst}=1$ and $n_{\rm imp}=0$.\cite{note-(ii),note-(ii)a} 
This state [Fig.~\ref{fig:schematic-2}(b)] is a Mott 
insulating state for the H sites. 
\par

\begin{figure}[t]
\begin{center}
\hskip -1mm
\includegraphics[width=8.0cm]{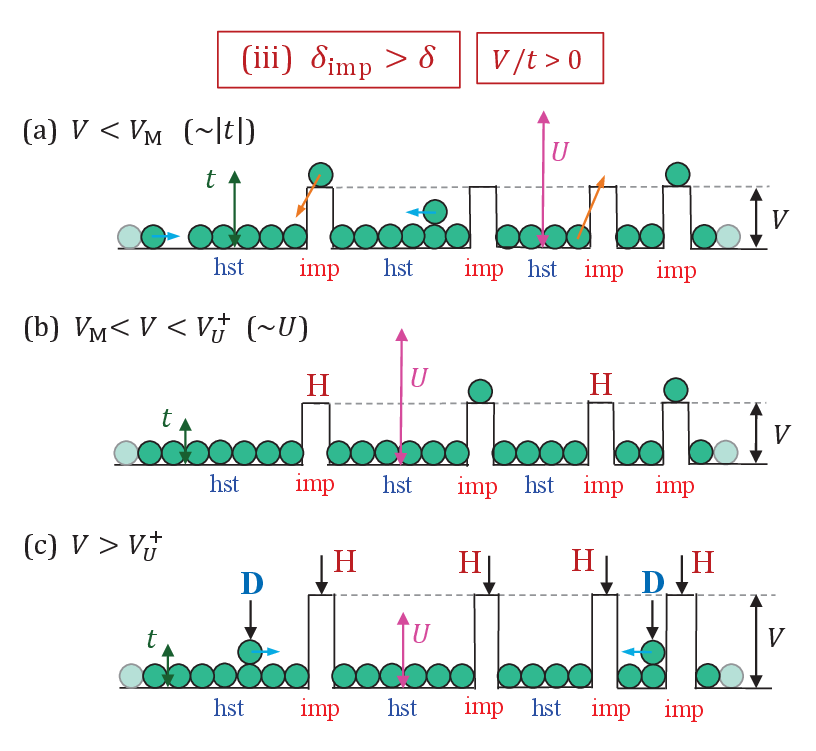}
\vskip -2mm
\caption{(Color online) 
Schematic figures similar to Figs.~\ref{fig:schematic-1} and
\ref{fig:schematic-2} for the case (iii) and $V/t>0$: 
(a) $V<V_{\rm M}$, (b) $V_{\rm M}<V<V_U^+$, and (c) $V>V_U^+$. 
Most notations are common to Figs.~\ref{fig:schematic-1} and 
\ref{fig:schematic-2}. 
For $V/t<0$, refer to Figs.~\ref{fig:schematic-1}(b) and 
\ref{fig:schematic-1}(c). 
}
\label{fig:schematic-3}
\end{center}
\vskip -7 mm
\end{figure}
For the case (ii) \dimp$=\delta$ and $V<0$, 
the mechanism is basically similar to the case (i) 
[Figs.~\ref{fig:schematic-1}(b) and \ref{fig:schematic-1}(c)]. 
For $V_U^-<V<0$ (or $V_{\rm M}$), the properties for $V=0$ are 
qualitatively preserved by the screening effects 
irrespective of \dimp$/\delta$ as shown in 
Ref.~\citen{proceedings1}. 
These effects are mainly achieved by the parameter $\theta$ in the present 
wave function. 
At $V=V_U^-$, however, anomalous behavior becomes clear; $m$ and the 
optimized parameters (not shown) exhibit discontinuities in contrast with 
the case (i). 
At $V_U^-/t$, the form of the FS changes, as discussed later. 
\par

In the case (iii) $\delta_{\rm imp}>\delta$ and 
$0<V<V_{\rm M}$, the features are similar to the case (ii) 
[see Figs.~\ref{fig:schematic-3}(a) and \ref{fig:schematic-2}(a)]. 
On the other hand, 
for $V_{\rm M}<V\lesssim V_U^+$, all H sites are virtually singly occupied: 
$n_{\rm hst}\sim 1$,\cite{note-nhst} and superfluous 
electrons singly occupy 
some of the I sites to avoid generating doublons in H 
sites [Fig.~\ref{fig:schematic-3}(b)]. 
This is allowed since $U>V$ and \dimp$>\delta$. 
As a result, free electrons vanish and the state becomes Mott insulating 
in a similar way to the case (ii) [Fig.~\ref{fig:schematic-2}(b)]. 
For $V\gtrsim U$, however, $n_{\rm hst}>1$, which 
means the superfluous electrons 
come to H sites and form doublons to earn 
the energy $V-U$. 
These doublons can move globally on H sites 
[Fig.~\ref{fig:schematic-3}(c)]; consequently, the state returns to 
conductive. 
Note that the charge carriers here are doublons and not holons 
as in most other cases. 
The electron-carrier density in H sites for $V/t\rightarrow\infty$ is 
$N/(N_{\rm s}-N_{\rm imp})$. 
It is natural that a transition point should arise 
between these 
two phases, which is $V_U^+$ ($\sim U$). 
There, discontinuities are also found in other quantities 
like $m$ [Fig.~\ref{fig:m-delimp}(a)] and $d$ (Fig.~\ref{fig:d-delimp}, 
discussed shortly) as well as the variational parameters (in 
Appendix\ref{sec:param}). 
As for $V<0$, the situation is basically the same as in the case (ii). 
\par
\begin{figure}[b]
\includegraphics[width=8.3cm]{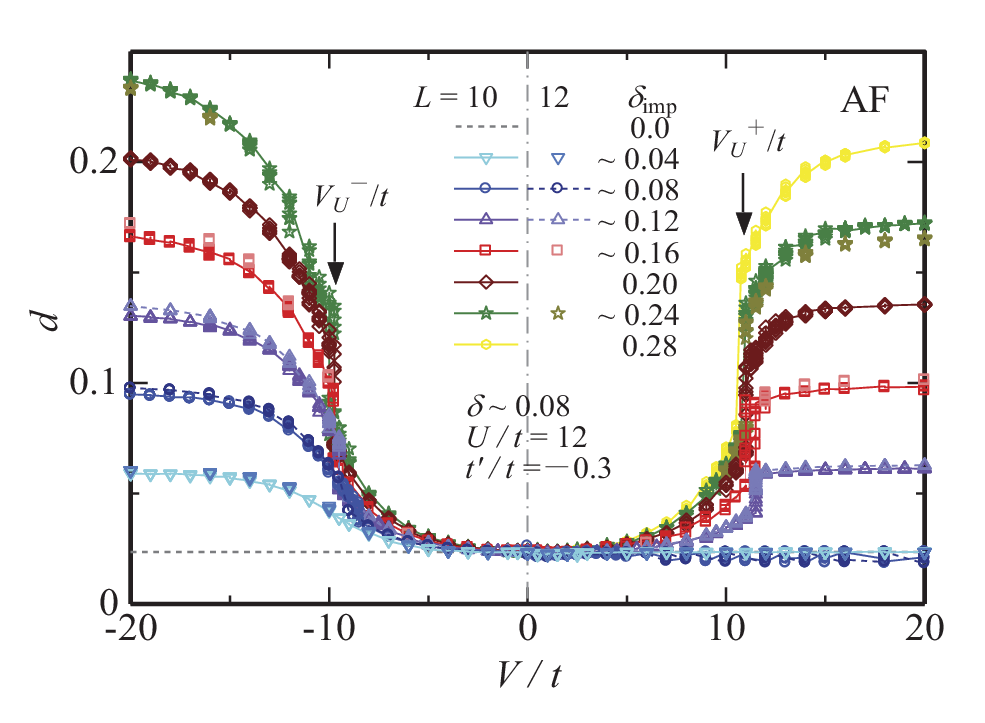} 
\vskip -5mm
\caption{(Color online) 
Average doublon density (double occupancy) versus $V/t$ for various values 
of $\delta_{\rm imp}$. 
The other model parameters are fixed as shown.
Anomalies corresponding to $V_U^\pm/t$ are indicated by arrows. 
VMC calculations become unstable for $\delta_{\rm imp}\gtrsim 0.20$ and 
$V\sim -U$. 
}
\label{fig:d-delimp}
\vskip -2mm
\end{figure}
To confirm the above picture, we calculate the average doublon density: 
\begin{equation}
d=\displaystyle\frac{1}{N_{\rm s}}
   \sum_{j=1}^{N_{\rm s}}\langle n_{j\uparrow}n_{j\downarrow}\rangle. 
\label{eq:d}
\end{equation}
In Fig.~\ref{fig:d-delimp}, $d$ is plotted versus $V/t$ for several values 
of $\delta_{\rm imp}$ with the other parameters fixed ($\delta=0.08$). 
Although no special behavior is found at $V_{\rm M}/t$ ($\sim 0$), 
anomalies or rapid changes at $V_U^\pm/t$ are clear for most cases. 
The exceptions are the cases of $\delta_{\rm imp}/\delta\le 1$ for 
$V>0$ [Figs.~\ref{fig:schematic-1}(a) and \ref{fig:schematic-2}(b)], 
where extra doublons do not appear. 
For $V>V_U^+$ and $\delta_{\rm imp}/\delta>1$, extra doublons on H sites 
[``D" in Fig.~\ref{fig:schematic-3}(c)] appear. 
On the other hand for $V<V_U^-$, finite $d$ corresponds to the doublons 
in the I sites 
[Fig.~\ref{fig:schematic-1}(c)].
Thus, we can roughly estimate the limiting values of $d$ as, 
\begin{equation}
d-d_0=\left\{
\begin{array}{ll}
\delta_{\rm imp} & \mbox{for}\quad V/t\rightarrow -\infty 
\\
\max~(\delta_{\rm imp}-\delta,~0) & \mbox{for}\quad V/t
\rightarrow +\infty
\end{array}
\right., 
\label{eq:d}
\end{equation}
where $d_0$ denotes $d$ at $\delta_{\rm imp}=0$, which is the contribution 
of creation and destruction processes of D-H pairs. 
\par

Finally, we point out that the behavior around $V=V_U^-$ is mild compared 
with that around $V=V_U^+$, especially, 
for $\delta_{\rm imp}<\delta$. 
This corresponds to the mild behavior of $m$ in Fig.~\ref{fig:m-delimp}(a), 
caused by the asymmetry with respect to Eq.~(\ref{eq:unitary}). 
\par 

\subsection{Momentum distribution function\label{sec:nk}}
\begin{figure*}[t]
\includegraphics[width=17.8cm]{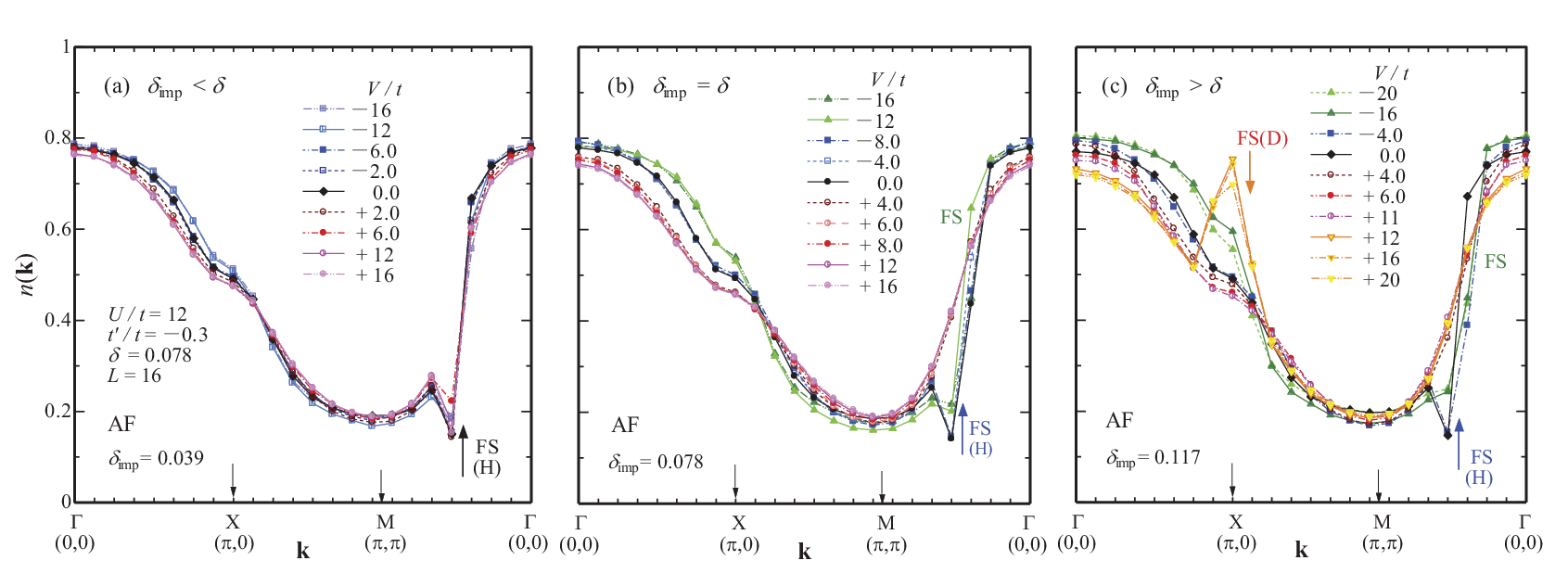}
\vskip -3 mm
\caption{(Color online) 
Momentum distribution functions along the path $\Gamma$-X-M-$\Gamma$ 
for the three cases: 
(a) $\delta_{\rm imp}/\delta<1$, 
(b) $\delta_{\rm imp}/\delta=1$, and
(c) $\delta_{\rm imp}/\delta>1$. 
The other model parameters are fixed as shown in (a). 
In each panel, data for typical values of $V/t$ are simultaneously plotted. 
The phase boundaries are 
$V_U^-/t\sim -9.0$ and $V_{\rm M}/t\sim 0.0+$ in (b), and 
$V_U^-/t\sim -9.5$, $V_{\rm M}/t\sim 0.5$, and $V_U^+/t\sim 11.5$ in (c). 
Three types of FS [FS, FS(H), FS(D)] are indicated (with arrows). 
The loci of X point $(\pi,0)$ and M point $(\pi,\pi)$ are indicated by 
small arrows on the horizontal axes. 
}
\vskip -5 mm
\label{fig:nk-dimp}
\end{figure*}
Next, we discuss the states in the light of the momentum distribution 
function,  
\begin{equation}
n({\bf k})=
\frac{1}{2}\sum_\sigma\langle c^\dag_{\bf k\sigma}c_{\bf k\sigma}\rangle, 
\label{eq:nk}
\end{equation}
which enables us to check whether the state has FS's (discontinuities) 
or not, namely, whether it is metallic or gapped.\cite{note-nk,xi,mu-chi} 
For the systems without translational symmetries like the present case, 
it may be inappropriate in a strict sense to define $n({\bf k})$, a 
function of wave number. 
However, as we showed in the previous 
reports\cite{proceedings2,proceedings3,proceedings4}, $n({\bf k})$ works 
properly as an indicator of 
conductivity similarly to the unform cases. 
Figure \ref{fig:nk-dimp} shows the three cases (i)--(iii), where 
$n({\bf k})$ is drawn along the path 
$(0,0)$--$(\pi,0)$--$(\pi,\pi)$--$(0,0)$ in ${\bf k}$ space for various 
values of $V/t$ with the other parameters fixed 
($U/t=12$, $t'/t=-0.3$, $\delta\sim 0.08$, and $L=16$). 
\par 

In Fig.~\ref{fig:nk-dimp}(a) [the case (i) $\delta_{\rm imp}<\delta$], 
$n({\bf k})$ is qualitatively the same for all the 
values of $V/t$: 
$n({\bf k})$ exhibits a hole pocket around 
${\bf k}=(\pi/2,\pi/2)$ and no discontinuity around ${\bf k}=(\pi,0)$. 
This indicates that the state basically does not change from that of 
the uniform case ($V=0$), namely, the type-(ii) metallic AF 
state.\cite{SY} 
This corresponds to the existence of holes in H sites 
[$n_{\rm hst}<1$ in Fig.~\ref{fig:density}(a)] irrespective of $V/t$. 
We name this phase AF-H(M) (see Table~\ref{table:phase}). 
The smooth behavior as a function of $V/t$ is 
consistent with those of $m$ 
[$\delta_{\rm imp}\sim 0.04$ in Fig.~\ref{fig:m-delimp}(a)] and $d$ 
(Fig.~\ref{fig:d-delimp}), which exhibit no anomalies at $V_U^\pm$. 
Incidentally, such pocket-type FS's are specific to the AF 
state. 
\par

Figure~\ref{fig:nk-dimp}(b) shows $n({\bf k})$ for 
$\delta_{\rm imp}=\delta$ [the case (ii)]. 
For $V>V_{\rm M}\sim 0$, $n({\bf k})$ loses FS's in all 
directions of ${\bf k}$, indicating that the state has a gap and is 
insulating [AF(I) phase]. 
This is a Mott insulating state off half filling 
($\delta>0$) discussed in the previous subsection 
[Fig.~\ref{fig:schematic-2}(b)]. 
In contrast, for $V_U^-<V<V_M$, the state has a clear (deep) hole 
pocket around 
${\bf k}=(\pi/2,\pi/2)$ similarly to that in Fig.~\ref{fig:nk-dimp}(a). 
At $V=V_U^-$, the depth of the hole pocket abruptly 
becomes shallow, and this situation remains for $V<V_U^-$ [AF(M) phase]. 
In fact, this shallow hole pocket vanishes for 
$\delta_{\rm imp}=\delta\gtrsim 0.1$ and such behavior is independent of 
the value of $U/t$ (not shown). 
Thus, we consider there is a phase transition without 
symmetry 
breaking or a crossover at $V=V_U^-$. 
\par 

Figure \ref{fig:nk-dimp}(c) shows the case (iii), $\delta_{\rm imp}>\delta$. 
For $V_{\rm M}<V<V_U^+$, $n({\bf k})$ is similar 
to that in the case (ii) indicating that the Mott-insulating region extends 
to a significant range of $\delta_{\rm imp}$. 
In contrast to the case (ii), for $V>V_U^+$ ($\sim U$), a FS of an electron 
pocket newly appears near the antinodal point $(\pi,0)$, meaning that 
conduction owing to hopping of electrons (doublons) occurs [AF-D(M) phase]. 
This aspect agrees with the mechanism explained in 
Fig.~\ref{fig:schematic-3}(c). 
For $V<V_{\rm M}$, the situation is basically the same 
as that in the case of (ii). 
\par

Now, we summarize the designations of the phases sorted in 
Table~\ref{table:phase} in Sect.~\ref{sec:UV-dep} [see also 
Figs.~\ref{fig:m-L-JPSJ} and \ref{fig:m-del_i-comp}].
For example, ``AF-D(M)" indicates a metallic (M) AF state with doublons 
(D, or electrons) as carriers, and AF~(M) an ordinary metallic AF state 
without electron or hole pockets. 
Thus, for $U>U_{\rm AF}$ (Fig.~\ref{fig:m-L-JPSJ}), the state for 
$\delta_{\rm imp}>\delta$ undergoes four phases, 
AF(M)--AF-H(M)--AF(I)--AF-D(M) as $V/t$ is varied from 
$-\infty$ 
to $\infty$ [Fig.~\ref{fig:nk-dimp}(c)]. 
For $\delta_{\rm imp}=\delta$, the phase AF-D(M) disappears 
[Fig.~\ref{fig:nk-dimp}(b)]; for $\delta_{\rm imp}<\delta$, only AF-H(M) 
appears [Fig.~\ref{fig:nk-dimp}(a)]. 
We will discuss $U/t$ and $\delta$ dependence in the next 
section. 
\par

\section{Phase Diagrams and Paramagnetic States\label{sec:PD}}
In this section, we construct several phase diagrams 
based on the states in the preceding section in a wide range of 
model parameters. 
\par
\begin{figure*}[t] 
\includegraphics[width=17.5cm]{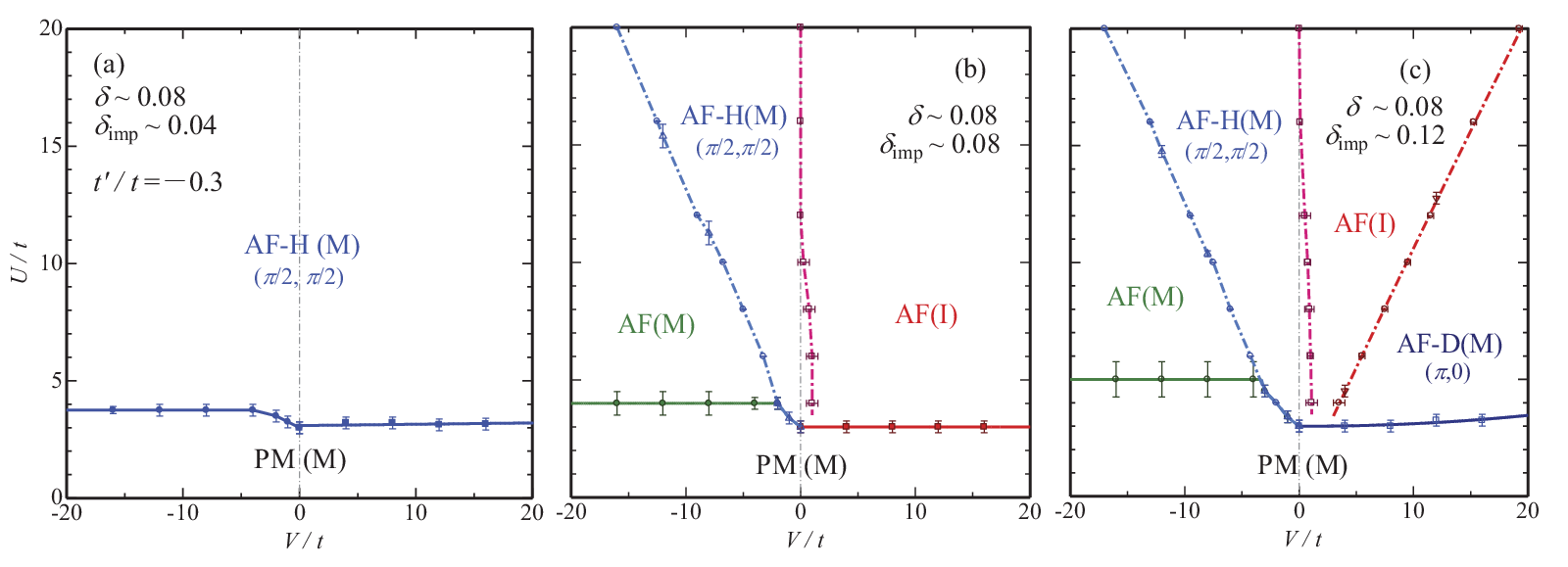}
\vskip -3 mm
\caption{(Color online) 
Phase diagrams in the $U$-$V$ space constructed using the AF wave functions 
of $L=10$--$16$ for three values (in the three regimes) of 
$\delta_{\rm imp}/\delta$: 
(a)~$\delta_{\rm imp}/\delta=0.5~(<1)$, 
(b)~$\delta_{\rm imp}/\delta=1$, and
(c)~$\delta_{\rm imp}/\delta=1.5~(>1)$ 
with the other parameters fixed ($t'/t=-0.3$, $\delta\sim 0.08$). 
``AF-H(M) ($\pi/2,\pi/2$)" [``AF-D(M) ($\pi,0$)"] indicates a metallic 
AF phase with 
hole-pocket [electron-pocket] FS's around ${\bf k}=(\pi/2,\pi/2)$ 
[($\pi,0$)]. 
``AF(M)" indicates an ordinary metallic AF phase without pocket 
FS's, and ``PM(M)" a metallic PM phase. 
Solid (dash-dotted) lines denote transitions (transitions or crossovers) 
with (without) symmetry breakings in these and later phase diagrams. 
}
\label{fig:PD-u12-a03}
\end{figure*}
\vskip -4 mm 
%
\subsection{Phase diagrams in $V$-$U$ space\label{sec:V-U}}
We start with the $V$-$U$ phase diagram for $t'/t\lesssim 0$, where 
the AF state for $V=0$ is type-(ii)\cite{SY}, namely, hole pockets arise 
near ${\bf k}=(\pi/2,\pi/2)$. 
Figure \ref{fig:PD-u12-a03} shows the three cases with $t'/t=-0.3$ fixed 
in common.
\par

Figure \ref{fig:PD-u12-a03}(a) shows the case (i) with \dimp$/\delta=0.5$. 
In this case, the phase at $U/t=12$ is 
AF-H~(M) for any $V/t$ [see Fig.~\ref{fig:nk-dimp}(a)]. 
The hole-pocket FS's appear near ${\bf k}=(\pi/2,\pi/2)$ and equivalent 
${\bf k}$ points in the diagonal directions,\cite{note-HP} which is 
qualitatively the same as the uniform case [type-(ii) AF state]. 
This AF-H~(M) phase occupies the whole area of $U>U_{\rm AF}$, and the 
properties gently vary as $U/t$ or $V/t$ varies, because the density 
of holes as carriers varies mildly as in Fig.~\ref{fig:density}(a). 
The value of AF transition point $U_{\rm AF}/t$ is almost 
constant: $\sim 3.0$ for $V/t>0$ and $\sim 3.75$ for $V/t\lesssim -4$, 
and these two constant values are connected via a mild curve 
for $-4\lesssim V/t<0$. 
For $U<U_{\rm AF}$, an ordinary metallic PM phase with a FS in any 
direction occupies the whole range of $V/t$. 
It is probable, however, that this PM state is unstable toward an 
Anderson-type insulating state by a smaller energy scale, which is 
out of scope of this paper. 
To summarize for $\delta_{\rm imp}/\delta<1$, the properties of the 
uniform state qualitatively survive even if $V$ is applied, and no Mott 
insulating state arises. 
\par

For $\delta_{\rm imp}/\delta=1$ in Fig.~\ref{fig:PD-u12-a03}(b), the two 
more phases AF(M) and AF(I) appear as discussed 
in Sect.~\ref{sec:property}. 
The AF-H(M) phase is limited to $V_U^-<V<V_{\rm M}$.
For $V<V_U^-$, the AF(M) phase 
[see Fig.~\ref{fig:nk-dimp}(b)] appears.\cite{note-AF}  
At the boundary between the AF(M) and AF-H(M) phases 
[$V=V_U^-$ ($\sim -U$)], a transition without symmetry breaking or 
a crossover arises, as mentioned before. 
It is important for $\delta_{\rm imp}/\delta=1$ that, for 
$V>V_{\rm M}$ ($\sim t$), a typical Mott insulating [AF(I)] state appears. 
In this state, all holons are captured in I sites 
and no superfluous holon exists in 
H sites regardless of $V/U$ [Fig.~\ref{fig:schematic-2}(b)].
The value of $V_{\rm M}/t$ is almost zero for $U/t\gtrsim 12$ and 
$\sim 1$ for $U\lesssim 8t$ (by and large, $V_{\rm M}/t\sim 0.5$). 
The area of the PM phase for small $U/t$ is almost the same as for 
$\delta_{\rm imp}/\delta<1$. 
\par

For $\delta_{\rm imp}/\delta>1$ in 
Fig.~\ref{fig:PD-u12-a03}(c), 
the situation in the attractive regime is similar to that of 
$\delta_{\rm imp}/\delta=1$. 
The important difference is that the Mott-insulating phase for 
$V>V_{\rm M}$ ends at $V=V_U^+$ ($\sim U$) and a metallic AF-D phase 
appears for $V>V_U^+$, in which electrons (doublons) are carriers 
as discussed in Figs.~\ref{fig:schematic-3}(c) and 
\ref{fig:nk-dimp}(c). 
The area of a Mott insulator ($V_{\rm M}<V<V_U^+$) becomes wider 
as $U/t$ increases; thus, impurity-induced Mott 
insulators occur in this class. 
The PM-AF boundary for small $U/t$ becomes a little larger 
than for $\delta_{\rm imp}/\delta=1$: 
$U_{\rm AF}/t\sim 5$ for $V/t\lesssim -3.3$ and $U_{\rm AF}/t=3$--$3.25$
for $V/t>0$. 
In this sense, the AF order becomes somewhat fragile.\cite{note-fragile} 
\par

\begin{figure}[t]
\begin{center}
\includegraphics[width=7.0cm]{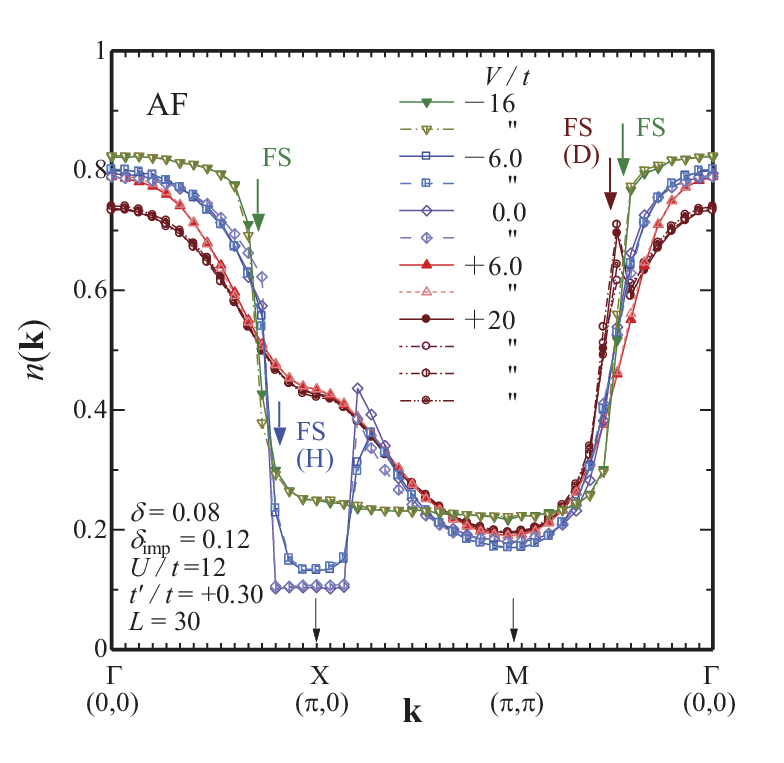} 
\vskip -2mm
\caption{(Color online) 
Momentum distribution functions for $t'/t=+0.3$ and 
$\delta_{\rm imp}/\delta=1.5$ ($>1$) along the path $\Gamma$-X-M-$\Gamma$. 
Data for typical values of $V/t$ are plotted: 
downward triangle (green) symbols are in the AF(M) area, square and 
diamond (blue) AF-H(M), upward triangle (red) AF(I), and circle (brown) 
AF-D(M).
The boundary values are $V_U^-/t\sim -9.8$, $V_{\rm M}/t\sim 4.0$, and 
$V_U^+/t\sim 17.5$. 
The three types of FS's [FS, FS(H), FS(D)] are indicated 
by arrows; `FS' corresponds to that of the PM(M) phase. 
Using the optimized variational parameters for $L=14$ and $16$, 
$n({\bf k})$ is computed for $L=30$ for close-up. 
}
\label{fig:nk-ap03} 
\end{center}
\vskip -7mm
\end{figure}
Next, we compare the above results for $t'/t=-0.3$ [type-(ii) AF] with 
those for $t'/t=+0.3$ [type-(i) AF]. 
As shown in the previous paper, for $V=0$,\cite{SY} 
the AF state has hole pockets near $(\pi/2,\pi/2)$ 
[$(\pi,0)$] and equivalent points in ${\bf k}$ space in the former [latter] 
type ($t'<t'_{\rm L}$ [$t'>t'_{\rm L}$] with $t'_{\rm L}/t\sim -0.05$). 
This property simply stems from the band structure of the extended square
lattice for $U/t=0$. 
Correspondingly, the aspects near $(\pi/2,\pi/2)$ in ${\bf k}$ space 
exchange with the aspects near $(\pi,0)$ when the sign of $t'/t$ is reversed. 
This is also the case for $V/t\ne 0$. 
We can grasp such situation by comparing Figs.~\ref{fig:nk-dimp}(c) and
\ref{fig:nk-ap03}, where $n({\bf k})$ is shown for $t'/t=+0.3$: 
the loci of hole and electron pockets are exchanged. 
\par

\begin{figure}[t]
\begin{center}
\includegraphics[width=6.5cm]{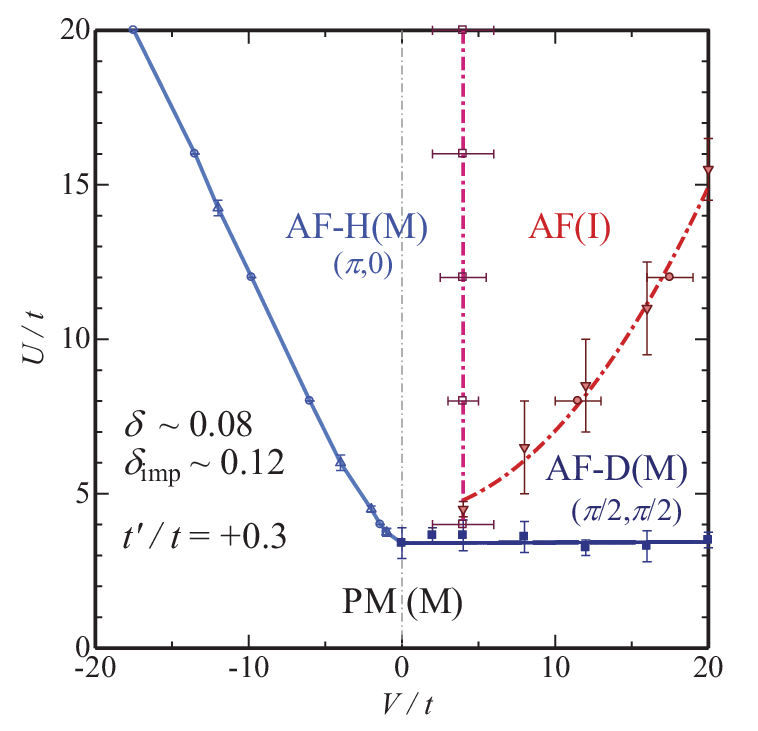} 
\vskip -3mm
\caption{(Color online) 
Phase diagram in the $U$-$V$ space for $t'/t=+0.3$ and 
$\delta_{\rm imp}/\delta=1.5$ ($>1$), constructed similarly to those in 
Fig.~\ref{fig:PD-u12-a03}(c).
The other notations are the same as Fig.~\ref{fig:PD-u12-a03}. 
} 
\label{fig:PD-ap03}
\end{center}
\vskip -4mm
\end{figure}
Figure~\ref{fig:PD-ap03} is a $V$-$U$ phase diagram for $t'/t=+0.3$, 
which corresponds to that for $t'/t=-0.3$ [Fig.~\ref{fig:PD-u12-a03}(c)].
In spite of the above differences in ${\bf k}$ space, the phase diagram
for $t'/t=+0.3$ is basically similar to that of 
$t'/t=-0.3$, except for the following differences. 
(I) The area of AF(M) is replaced by PM(M). 
(II) The area of AF(I) shifts or expands to the 
large-$V/t$ direction. 
(III) The boundary between the AF(I) and AF-D(M) phases is 
less clear for $t'/t=+0.3$. 
(IV) The loci of the hole and electron pockets are 
mutually opposite in AF-H(M) and AF-D(M) phases. 
Point (IV) was already discussed above. 
The point (I) is insignificant because the range exhibiting 
an AF order along the $\delta_{\rm imp}/\delta$ axis for $V<V_U^-$ simply 
shrinks (in other words, $\delta_{\rm imp}^{({\rm c})}$ decreases) 
for $t'/t=+0.3$ as can be seen by comparing Figs.~\ref{fig:m-delimp}(a) and 
\ref{fig:m-delimp}(b).\cite{note-ii} 
We will discuss this point again in Sect.~\ref{sec:V-delta}. 
Points (II) and (III) stem from the difference of the behavior around 
$V=V_U^+$ near half filling discussed for Figs.~\ref{fig:m-delimp} and 
\ref{fig:m-hf-L}. 
The transition at $V_U^+/t$ for $t'/t=+0.3$ is more gentle than that 
for $t'/t=-0.3$, and firm AF order survives to larger values of $V/t$ 
for $t'/t=+0.3$. 
The energy gain owing to the hole pockets near $(\pi,0)$ for $t'/t=+3.0$ 
is larger than that near $(\pi/2,\pi/2)$ for $t'/t=-0.3$.
The value of $V_{\rm M}/t$, which we determined by the vanishing of hole 
pockets, is almost independent of $U/t$. 
\par

\begin{figure*}[t]
\begin{center}
\includegraphics[width=14.0cm]{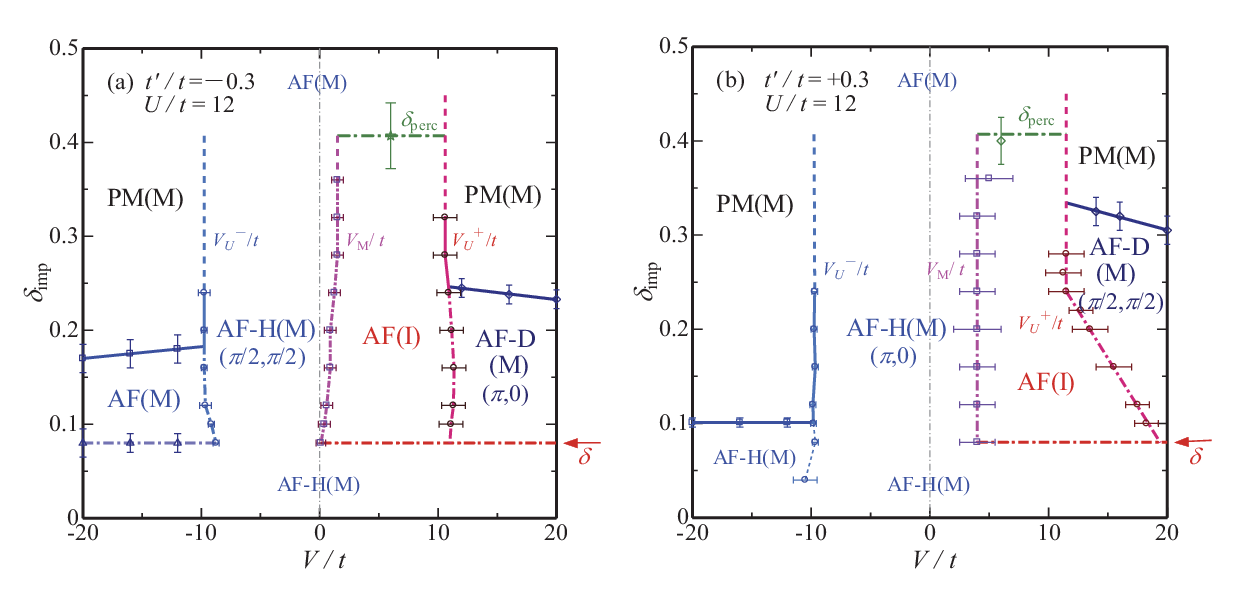} 
\vskip -3mm
\caption{(Color online) 
Phase diagrams in the $V$--$\delta_{\rm imp}$ space for (a) $t'/t=-0.3$ and 
(b) $t'/t=+0.3$, constructed using the AF state. 
In both cases, we put $U/t=12$ and $\delta=0.08$. 
The abbreviations of the phases and the meaning of solid and dash-dotted 
boundary lines are common to Figs.~\ref{fig:PD-u12-a03} and 
\ref{fig:PD-ap03}. 
Dashed lines for large $\delta_{\rm imp}$ are speculated boundaries, 
which are not determined in the present VMC calculations. 
$\delta_{\rm perc}$ indicates the percolation threshold for the square 
lattice with diagonal connection ($\delta_{\rm perc}=0.407\cdots$). 
On the boundary between AF(I) and AF-H(M) for $\delta_{\rm imp}/\delta=1$ 
and $V/t>0$, the state is AF(I). 
Because the boundaries between AF-H(M) and 
AF(M, $\delta_{\rm imp}\gtrsim 0.4$) phases are indistinct in both cases, 
we draw no boundaries. 
At the thin dashed line for $V/t\sim -10$ and small $\delta_{\rm imp}$ 
in (b), some quantities exhibit discontinuities, although the phases on 
both sides are AF-H(M). 
} 
\label{fig:PD-dimp-V}
\end{center}
\vskip -7mm
\end{figure*}
%
\subsection{In $V$-$\delta_{\rm imp}$ space\label{sec:V-delta}}
For $U\gtrsim U_{\rm AF}$ [$\delta\lesssim\delta^{(\rm c)}$], $U$ 
[$\delta$] plays a subsidiary role in $V$-$\delta_{\rm imp}$ plane, 
because the stability of the state is principally scaled by $V/U$ 
[$\delta_{\rm imp}/\delta$]. 
Figure \ref{fig:PD-dimp-V}(a) shows the phase diagram for a typical 
parameter set, $U/t=12$, $\delta=0.08$, and $t'/t=-0.3$. 
The dilute-impurity area ($\delta_{\rm imp}<\delta=0.08$) is occupied by
the AF-H phase irrespective of $V/t$ as shown in 
Fig.~\ref{fig:PD-u12-a03}(a). 
When $V<V_U^-$, with increasing \dimp,
the AF-H state changes to an AF(M) state 
without hole pockets roughly at $\delta_{\rm imp}/\delta=1$. 
At this AF--AF-H boundary, all quantities and parameters are smooth. 
As \dimp increases, however, the magnetic moment in the 
AF(M) phase diminishes and continuously vanishes at 
$\delta_{\rm imp}\equiv\delta_{\rm imp}^{\rm AF}\sim 2\delta$. 
The state for $\delta_{\rm imp}>\delta_{\rm imp}^{\rm AF}$ is a PM state 
with an anisotropic FS.\cite{note-AF} 
For $V_U^-<V<V_{\rm M}$, 
the AF-H phase continues from the dilute-impurity area. 
At the boundary between AF-H and AF (or PM) phases ($V=V_U^-$), 
almost all quantities and variational parameters exhibit discontinuities 
(total energy exhibits a cusp), although clear FS exists near 
${\bf k}=(\pi/2,\pi/2)$ in both phases and therefore the symmetries are 
preserved. 
As $\delta_{\rm imp}$ increases further, $m$ 
somewhat increases and simultaneously the hole pocket around 
${\bf k}=(\pi/2,\pi/2)$ becomes shallow and vanishes for 
$\delta_{\rm imp}\gtrsim 0.40$,\cite{note-dense} but the FS near 
$(\pi/2,\pi/2)$ remains. 
This indicates that the AF-H state and the AF state (for 
$\delta_{\rm imp}\gtrsim 0.40$) belong to the same symmetric group and 
exhibit metallic behavior, although the current flows through 
the I sites besides the H sites for $\delta_{\rm imp}>\delta_{\rm perc}$. 
\par

For $V>V_{\rm M}$ ($\sim 0$), a typical Mott insulating 
state is realized in the H-site area as shown in 
Fig.~\ref{fig:PD-u12-a03}(b). 
The aspect for $\delta_{\rm imp}>\delta$ is 
different from that for $\delta_{\rm imp}=\delta$, as discussed for 
Fig.~\ref{fig:schematic-3}.
As studied in Ref.~\citen{proceedings4}, it is probable 
that the insulating AF state continues up to 
the percolation threshold $\delta_{\rm perc}$ and the conduction owing to 
percolation occurs in the I sites for $\delta_{\rm imp}>\delta_{\rm perc}$. 
Because this conductive state cannot be appropriately described in the 
present wave function, we leave details for future studies. 
For $V>V_U^+$, the AF-D state is realized. 
In this phase, $m$ decreases as $\delta_{\rm imp}$ 
increases and vanishes probably with small discontinuity at 
$\delta_{\rm imp}^{\rm AF}$. 
Within AF-D phase, the electron pockets near $(\pi,0)$ are preserved, 
but vanish in PM phase for $\delta_{\rm imp}>\delta_{\rm imp}^{\rm AF}$, 
although free doublons must also play a main role for conduction in the 
PM state.\cite{note-AFM} 
\par

Because the case of $(-V/t,1-\delta_{\rm imp})$ is equivalent to the case 
of $(V/t,\delta_{\rm imp})$ as we mentioned in Sect.~\ref{sec:model}, 
the phase diagram for $\delta_{\rm imp}>0.5$ should become 
the reverse of Fig.~\ref{fig:PD-dimp-V}(a) with respect to 
$(V/t,\delta_{\rm imp})=(0,0.5)$. 
\par

Figure~\ref{fig:PD-dimp-V}(b) shows the case of $t'/t=+0.3$.
Although the situation is similar to that for $t'/t=-0.3$, some details 
are different as itemized below: 
({\it i}) For $V<V_U^-$, the hole pocket around ${\bf k}=(\pi,0)$ 
becomes shallow as $\delta_{\rm imp}$ increases from $0$ and vanishes 
roughly at $\delta_{\rm imp}^{\rm AF}$. 
Therefore, the AF phase without hole pockets does not appear. 
The value of the boundary between PM and AF-H phases 
$\delta_{\rm imp}^{\rm AF}$ becomes much smaller ($\sim 0.1$). 
This is the origin of the PM phase extending to the area of large $U/t$ 
and small $V/t$ in Fig.~\ref{fig:PD-ap03} ($\delta_{\rm imp}=0.12$). 
({\it ii}) A trace of the boundary at $V_U^-/t$ 
(for $\delta_{\rm imp}>\delta_{\rm imp}^{\rm AF}$) lingers down to 
the regime of $\delta_{\rm imp}<\delta_{\rm imp}^{\rm AF}$ (blue dashed 
line), where quantities such as $m$ and $d$ still exhibit a discontinuity, 
but becomes smooth as $\delta_{\rm imp}$ decreases. 
Thus, the phases in both sides of $V_U^-/t$ for 
\dimp$<\delta_{\rm imp}^{\rm AF}$ belong to the same AF-H phase. 
({\it iii}) For $V_U^-<V<V_{\rm M}$, the hole pocket near $(\pi,0)$ 
becomes shallow as $\delta_{\rm imp}$ increases, but the trace of the 
pocket remains even at $\delta_{\rm imp}\sim 0.42$.\cite{note-ins} 
({\it iv}) The boundary $V_M/t$, which is determined by the vanishing of 
the hole-pocket FS, shifts to a somewhat large value of $V/t$ ($\sim 4$). 
For small values of $\delta_{\rm imp}$, the value of $V_U^+/t$, 
which is determined by the appearance of electron-pocket FS near 
${\bf k}=(\pi/2,\pi/2)$ (cf.~Fig.~\ref{fig:nk-ap03}), also shifts to 
a large value of $V/t$.  
({\it v}) The area of AF-D phase for $V>V_U^+$ extends to the 
large-$\delta_{\rm imp}$ direction, and the PM phase recedes in contrast 
to that for $V<V_U^-$. 
\par

As an important point in the $V$--$\delta_{\rm imp}$ phase diagrams, 
the overall features only weakly depend on $t'/t$ and the impurity-induced 
Mott insulators appear in a realistic range: 
$V_{\rm M}<V<V_U^+$ and 
$\delta\le\delta_{\rm imp}\lesssim\delta_{\rm perc}$ (red [AF(I)] zones in 
Fig.~\ref{fig:PD-dimp-V}). 
\par

\subsection{Paramagnetic state\label{sec:PM}}
\begin{figure}[t]
\begin{center}
\includegraphics[width=6.0cm]{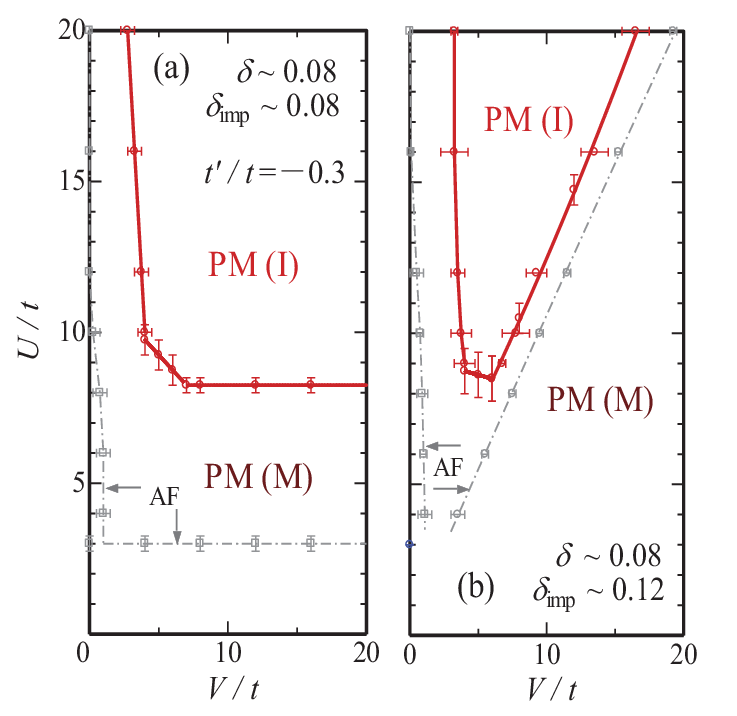} 
\vskip -3mm
\caption{(Color online) 
Phase diagrams of the PM state in the $U$-$V$ plane for $t'/t=-0.3$ and 
(a) \dimp$/\delta=1$, (b) $1.5$. 
The notations are the same as Fig.~\ref{fig:PD-u12-a03}. 
The whole area of $V/t<0$, which is omitted, is occupied by the PM(M) 
state. 
For comparison, the metal-insulator boundaries of the AF state 
[shown in Figs.~\ref{fig:PD-u12-a03}(b) and \ref{fig:PD-u12-a03}(c)] 
are also drawn in gray. 
} 
\label{fig:PD-u12-a03-para}
\end{center}
\vskip -7mm
\end{figure}
The area of PM states realized by overcoming the AF state is limited 
to a small-$U/t$ regime ($U<U_{\rm AF}$ in Fig.~\ref{fig:PD-u12-a03}) or 
large-$|V|/t$ and large-$\delta_{\rm imp}$ regimes ($|V|>|V_U^\pm|$ 
and $\delta_{\rm imp}>\delta_{\rm imp}^{\rm AF}$ in 
Fig.~\ref{fig:PD-dimp-V}), as mentioned. 
In this area, the PM state is always metallic with a FS in all directions. 
\par

In the following, we discuss the PM state  hidden by the AF state; 
this state possibly appears if the AF order is suppressed for some reason. 
Figure~\ref{fig:PD-u12-a03-para} shows the phase 
boundaries of such hidden PM states in the $U$-$V$ 
space for $t'/t=-0.3$.\cite{note-PM} 
For $\delta_{\rm imp}<\delta$ (not shown), 
the PM state, which occupies the whole $U$-$V$ space, 
is an ordinary metallic state with a full FS. 
For $\delta_{\rm imp}\ge\delta$ and $V>0$, 
however, Mott insulating states [PM(I)] 
are realized in the areas surrounded by solid (red) lines in 
Fig.~\ref{fig:PD-u12-a03-para}(a) for \dimp$/\delta=1$, and 
Fig.~\ref{fig:PD-u12-a03-para}(b) for \dimp$/\delta>1$; 
PM(I) area is $V_{\rm M}<V<\infty$ for \dimp$/\delta=1$ 
and $V_{\rm M}<V<V_U^+$ for \dimp$/\delta>1$, where $V_{\rm M}\sim 3t$ 
and $V_U^+\sim U-3t$. 
In the PM(I) phase, discontinuities of $n({\bf k})$ (FS) vanish in 
all directions of ${\bf k}$ (not shown). 
Considering the behaviors of $d$, $n_{\rm hst}$ and $n_{\rm imp}$ (not 
shown), we conclude that the mechanism of this PM Mott transition 
is the same as that of the AF state discussed in Sect.~\ref{sec:property}. 
Although we have not mentioned, the situation for $t'/t>0$ is qualitatively 
the same. 
The FC-type Mott transitions occur regardless of magnetism. 
\par

\begin{figure}[b]
\begin{center}
\includegraphics[width=7.5cm]{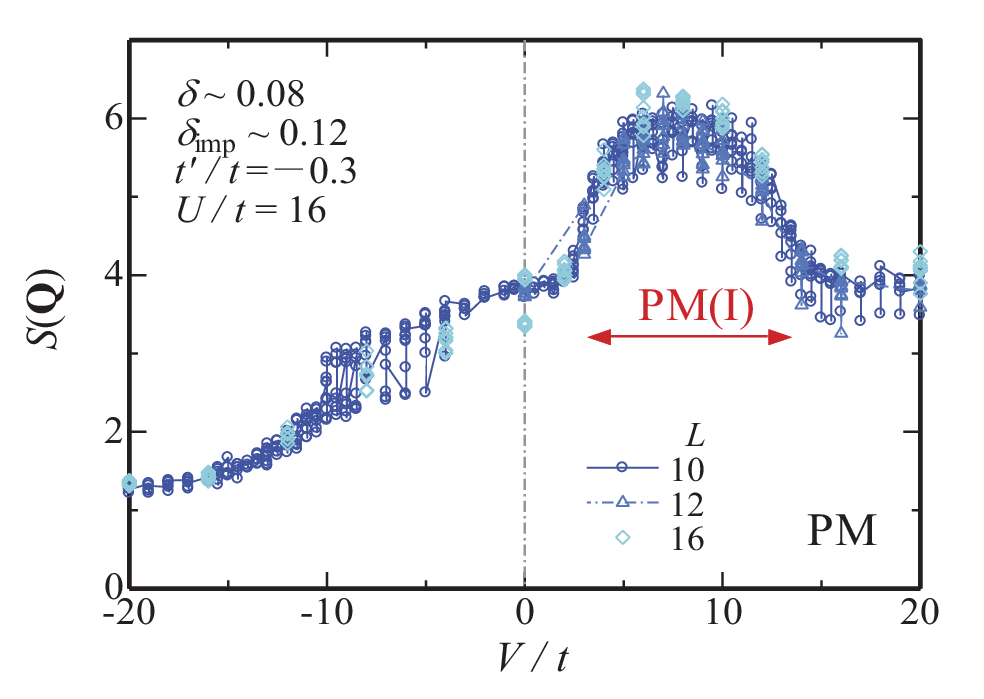} 
\vskip -3mm
\caption{(Color online) Spin structure factor at ${\bf q}={\bf Q}=(\pi,\pi)$ 
versus $V/t$ for the PM state. 
The two-way (red) arrow indicates the range where the state is a Mott 
insulator. 
} 
\label{fig:sq-pi-pi-JPSJ}
\end{center}
\vskip -5mm
\end{figure}

The ranges of PM(I) always shrink compared with 
those of AF cases shown in gray in Fig.~\ref{fig:PD-u12-a03-para}, 
indicating that the PM state is less localized. 
Figure~\ref{fig:sq-pi-pi-JPSJ} shows the spin structure factor, 
\begin{equation} 
S({\bf q})=\frac{1}{N_{\rm s}}\sum_{ij}{e^{i{\bf q}
\cdot({\bf R}_i-{\bf R}_j)} 
\left\langle{S_{i}^zS_{j}^z}\right\rangle}, 
\label{eq:sq}
\end{equation} 
at ${\bf q}={\bf Q}=(\pi,\pi)$ versus $V/t$ for a typical parameter 
set which passes through the PM(I) area. 
In Fig.~\ref{fig:sq-pi-pi-JPSJ}, $S({\bf Q})$ markedly increases in the 
range of the Mott insulator denoted by a red 
arrow; it is natural that magnetic correlation is 
enhanced, when the conduction electrons are localized. 
\par

\section{Summary and Discussions\label{sec:sum}} 
In this paper, we elucidated a basic mechanism and some aspects of 
filling-control-type Mott transitions in the light of randomness in the
site potential. 
To capture the essence, we adopted a simple model [impurity Hubbard model, 
Eqs.~(\ref{eq:Hamil})--(\ref{eq:Himp})] on extended square lattices
and method [an orthodox variational wave function, Eq.~(\ref{eq:Jastrow})], 
and performed quantitative Monte Carlo calculations for antiferromagnetic 
(AF) and paramagnetic (PM) states. 
We confirmed that FC-type Mott transitions are properly 
understood within the present model. 
Taking advantage of various symmetries, we focused on the cases of 
less than half filling ($n<1$).
Our main results are itemized below. 
\par

(1) 
In respect of the impurity potential ${\cal H}_{\rm imp}$ 
[Eq.~(\ref{eq:Himp})], two parameters, $V/U$ and 
$\delta_{\rm imp}/\delta$, are crucial for determining the boundaries of 
phases including Mott insulators. 
Studying sublattice magnetization $m$ for the AF state realized for 
$U>U_{\rm AF}$ ($\sim 3t$--$5t$), we showed that the state undergoes 
phase transitions at most three values of $V/t$ [$V_U^\pm$ ($\sim \pm U$), 
$V_{\rm M}$ (small positive)]. 
For $\delta_{\rm imp}/\delta<1$, there is no singular point. 
For $\delta_{\rm imp}/\delta=1$, singular behavior is observed at $V_U^-$ 
and $V_{\rm M}$.
For $\delta_{\rm imp}/\delta>1$, the three transitions appear. 
\par

(2) 
By studying the electron densities on the I sites ($n_{\rm imp}$) 
and H sites ($n_{\rm hst}$) and the momentum distribution function 
$n({\bf k})$, the features of each phase were specified. 
For instance for $\delta_{\rm imp}/\delta>1$ ($t'/t<0$) 
[Fig.~\ref{fig:density}(c) and Fig.~\ref{fig:nk-dimp}(c)],
where the most 
diverse phases appear, the phase for $V<V_U^-$ is an ordinary metallic 
AF state [AF(M)] with small $m$ and a full Fermi surface.  
The phase for $V_U^-<V<V_{\rm M}$ is an unusual metallic AF 
state [AF-H(M)] with robust $m$ and hole-pocket Fermi 
surfaces around ${\bf k}=(\frac{\pi}{2},\frac{\pi}{2})$ and equivalent 
${\bf k}$ points. 
Since the effects of $V$ are intensely screened by those 
of $U$ in this phase, the properties of the uniform 
state ($V=0$) prevail. 
A Mott insulating state [AF(I)] emerges for $V_{\rm M}<V<V_U^+$ 
[see (3)]. 
The phase for $V>V_U^+$ is another unusual metallic AF state 
[AF-D(M)] with small $m$ and electron-pocket Fermi surfaces 
around ${\bf k}=(\pm\pi,0)$ and $(0,\pm\pi)$. 
\par

(3) 
For $\delta_{\rm imp}/\delta=1$ and $V>V_{\rm M}$, a stable 
insulating state 
[AF(I)] appears, in which every H (I) site is singly occupied (empty) 
except local fluctuations. 
Namely, half filling is realized in the H sites, where conduction 
should occur for $\delta_{\rm imp}<\delta_{\rm perc}$ 
($\delta_{\rm perc}$: percolation threshold). 
In the similar mechanism, the AF(I) phase appears for 
$\delta_{\rm imp}/\delta>1$ and $V_{\rm M}<V<V_U^+$. 
In this case, the state becomes less stable. 
The basic mechanism of the present FC-type Mott transition is readily 
understood in a similar manner of band-width-control 
Mott transitions 
[Figs.~\ref{fig:schematic-2}(b) and \ref{fig:schematic-3}(b)]. 
On the basis of (2) and (3), we constructed phase 
diagrams in $V$-$U$ and $V$-$\delta_{\rm imp}$ planes 
(Figs.~\ref{fig:PD-u12-a03} and \ref{fig:PD-dimp-V}). 
\par

(4) 
Within our setup, the space where the PM (normal) state becomes 
stable against the AF state is restricted to the areas of small $U/t$ 
or large $\delta_{\rm imp}$ with $|V|>|V_U^\pm|$. 
The PM states are always conductive. 
Insulating PM states are realized only when AF and other states are 
prevented for some reason. 
The area of the PM(I) phase is narrower than that of 
the AF(I) phase (Fig.~\ref{fig:PD-u12-a03-para}), indicating that magnetic 
correlation strengthens the Mott insulating phases. 
According to the behavior of $S({\bf q})$, magnetic correlation is 
enhanced in the PM(I) phase. 
\par

(5) 
Because the symmetry with respect to $V$ and $t'$ at half 
filling\cite{proceedings3} (e.g. Fig.~\ref{fig:m-hf-L}) is broken for 
$\delta\ne 0$, we considered how $t'/t$ dependence evolves as $\delta$ 
increases. 
The asymmetric features at $\delta=0$ more or less remain until the cases 
of large $\delta$. 
In particular, the locations of hole pockets and electron pockets 
[$(\frac{\pi}{2},\frac{\pi}{2})\leftrightarrow(\pi,0)$] in the AF-H(M) 
and AF-D(M) phases are reversed in replacing $t'$ by $-t'$. 
Meanwhile, most differences between $t'$ and $-t'$ in the phase diagrams
seem quantitative. 
\par

Here, we compare our results with previous studies. 
\par

$\langle 1\rangle$ 
As mentioned in Sect.~\ref{sec:intro}, almost all studies on Mott 
transitions in disordered systems have used the AH model at half filling, 
namely aimed at BWC-type transitions. 
Among them, there are some studies treating metallization 
(insulator-to-metal transition) using disorder 
potentials.\cite{Suarez,Heidarian} 
These results are related to the metallic states found 
in our studies:\cite{proceedings3} The parts of 
their systems called ``spread puddles", which become partial filling and 
thus conductive, will correspond to our H sites. 
On the other hand, we have not found studies dealing with FC-type Mott 
transitions using the IH model off half filling. 
\par

$\langle 2\rangle$ 
Heavy electron systems composed of itinerant $d$ 
and localized $f$ electrons and
strongly correlated multiorbital systems show orbital-selective 
Mott transitions.\cite{OSMott1,OSMott2} 
There is an analogy between such multiorbital systems and 
the present system, when the part of H sites and that of I sites are 
considered as two distinct orbitals. 
Let us consider the cases of less-than-half filling.\cite{note-more} 
Because the I sites are isolated 
for $\delta_{\rm imp}<\delta_{\rm perc}$, whether the 
system is insulating or not depends on the behavior of the H sites. 
In the insulating regime, $n_{\rm imp}$ is adjusted so that $n_{\rm hst}$ 
will be half filling. 
For $\delta_{\rm imp}>\delta_{\rm perc}$, 
on the other hand, the system is conductive irrespective of the situation 
of the H sites, because the I sites are conductive.
\par

$\langle 3\rangle$ 
In this study, we left Anderson localization 
out of consideration, because we assumed that the energy scale of 
Anderson localization 
is sufficiently smaller than those of the Mott 
transitions ($U$, $V$). 
It is possible that the conductive states appearing in this study 
become Anderson insulators. 
However, pursuing of such phenomena is outside the scope of the present 
paper. 
\par

Finally, we refer to possible directions of future research. 
\par

[1] 
Another candidate state for strongly repulsive correlations is an 
anisotropic superconducting (SC) states, especially, of 
$d_{x^2-y^2}$-wave symmetry. 
SC wave functions similar to the present $\Psi$ [Eq.~(\ref{eq:Jastrow})] 
can be dealt with in the present VMC procedure with the aid of 
Bogoliubov-de~Gennes equation.\cite{BDG} 
Preliminary calculations\cite{RSato} have yielded the results which combine 
the present results with the previous ones for a uniform model.\cite{YOTKT} 
\par

[2] 
The wave functions used in this study were simple. 
For instance, the many-body projector ${\cal P}_{\rm MB}$ 
[Eq.~(\ref{eq:MB})] does not distinguish I and H sites. 
However, a single variational parameter (e.g. $\zeta_{\rm d}$ or 
$\zeta_{\rm h}$) that equally manages H and I sites can incur an internal 
contradiction when different actions are required according to the attributes 
of the target sites (H or I) or according to the local 
electron configurations around them. 
The incidence rate of such occasions increases as 
$\delta_{\rm imp}$ (and 
$\delta$) increases. 
For such parameters (e.g.~$\delta_{\rm imp}\gtrsim\delta_{\rm perc}$), 
the present VMC calculations did not converge.
To study such parameter spaces, it is indispensable to 
introduce new projection operators 
which distinguish I and H sites or individual configurations 
of impurities and electrons around the target sites. 
This indicates that we should employ the so-called 
correlated product states 
(CPS),\cite{CPS} in which a projector assigns a weight to a configuration 
in a finite-size (e.g.~5 sites) cluster. 
\par

[3] 
In connection with the above discussion, the research in this line 
should be developed to more realistic Hamiltonians including 
the Anderson-Hubbard model. 
More delicate trial functions have to be introduced 
than those treated here. 
Because the number of variational parameters will become large (including 
CPS mentioned in [2]), 
the stochastic reconfiguration method or the 
conjugate gradient method\cite{SRM} should be 
necessary for the optimization. 
\par

\section*{Acknowledgments}
The authors thank Ryo Sato, Yoji Koike and Tadashi Adachi for useful 
discussions and information. 
This work is supported in part by Grants-in-Aid from JSPS KAKENHI 
Grant Numbers JP17J00670 and JP16K05428.
\par

\appendix
\section{Dopants in Cuprate Superconductors\label{sec:cuprates}}
%
\begin{figure}[t]
\begin{center} 
\vskip 0mm
\includegraphics[width=8.8cm,clip]{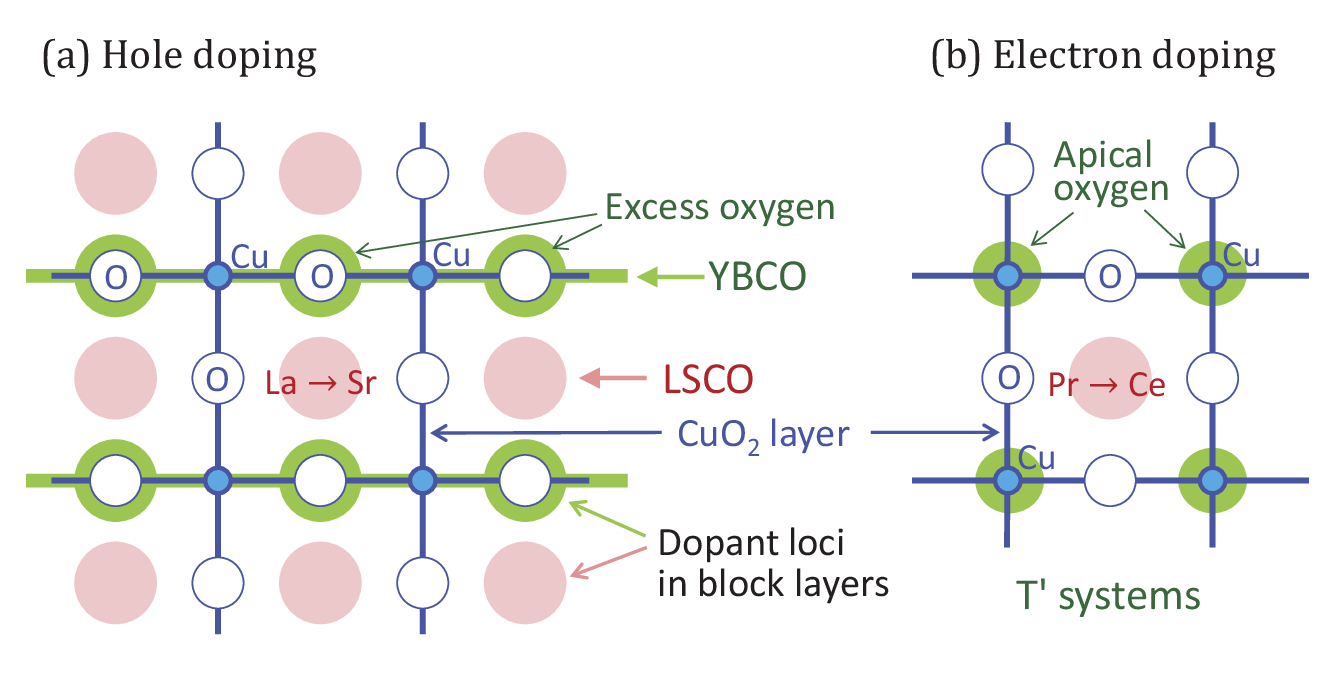} 
\end{center} 
\vskip -3mm
\caption{(Color online) 
Locations of impurities in typical cuprate superconductors viewed from 
the $c$-axis (laminating) direction. 
A block layer, in which dopants and/or apical oxygen sit, and a CuO$_2$ 
(conduction) layer are drawn together. 
Components in the CuO$_2$ layer are shown in a dark color (blue). 
In (a), the locations of dopants in the block layer for LSCO and YBCO 
are indicated by pale (pink) and deep (green) shaded circles, respectively. 
In (b), the locations of a dopant and apical oxygen atoms in the block 
layer in PLCCO etc. are indicated by pale (pink) and deep (green) shaded 
circles, respectively. 
}
\label{fig:loci} 
\vskip -6mm
\end{figure}
Here, we briefly explain the mutual locations of dopants and conduction 
sites in cuprate superconductors. 
Schematic configurations of a few typical compounds are shown 
in Figs.~\ref{fig:loci}(a) (hole-doped case such as LSCO and YBCO) 
and \ref{fig:loci}(b) (electron-doped case like PLCCO).
Carrier dopants in cuprates sit in a block layer 
(represented by pink and green circles), 
which is adjacent to 
the conduction (CuO$_2$) layer (represented by blue circles and lattice). 
Practically, the distance between the two layers is a few angstroms. 
\par

Now, we assume as a simple approximation that a dopant affects only 
the nearest Cu sites in the conduction layer. 
Then, in LSCO in (a) where La is replaced by Sr 
(pink circles), and PCCLO in (b) where 
Pr is replaced by Ce (pink circles),  
a dopant affects four Cu sites. 
On the other hand, in YBCO in (a) 
where excess oxygens exist (green circles), a dopant 
affects two Cu sites, while 
T'-structure compounds\cite{E-doped,Adachi} in (b) 
where apical oxygens exist (green circles), a dopant 
affects a Cu site. 
Therefore, the number of I sites per dopant is different for 
different compounds even in the present primitive 
approximation. 
\par

\section{Optimized Variational Parameters\label{sec:param}}
\begin{figure}[b] 
\begin{center}
\vskip 0mm
\hskip -2mm
\includegraphics[width=7.5cm]{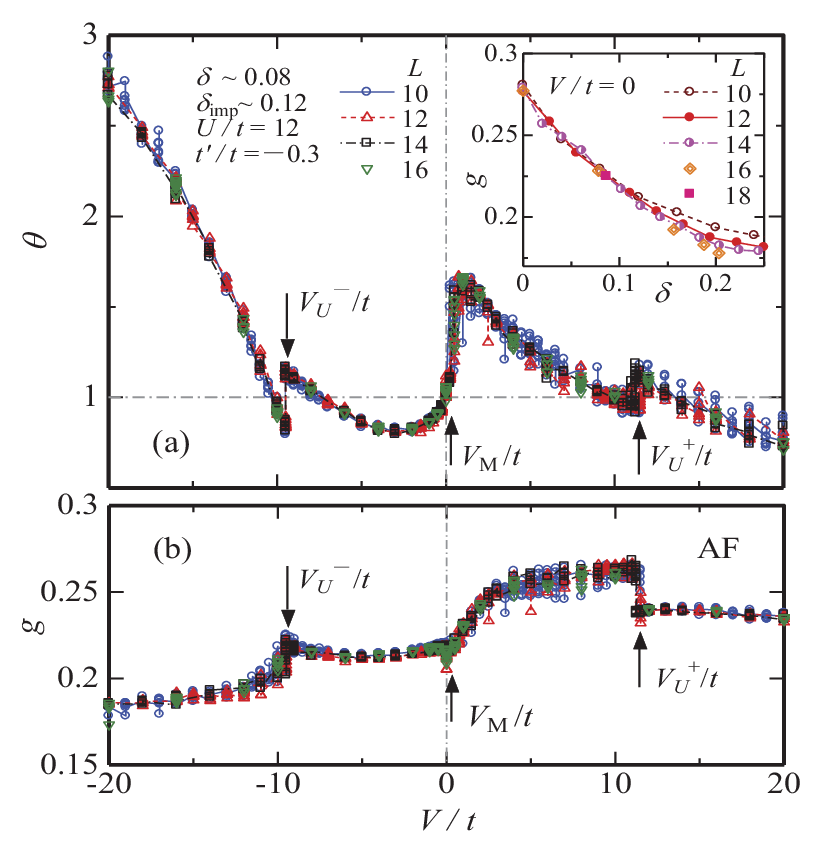} 
\vskip -3.5mm
\caption{(Color online) 
Optimized variational parameters that control onsite charge density, 
(a) $\theta$, and (b) $g$, versus $V/t$ for the case (iii) 
($\delta_{\rm imp}>\delta$). 
The anomalies corresponding to $V_U^\pm/t$ and $V_{\rm M}/t$ are indicated 
by arrows. 
The inset in (a) exhibits $g$ as a function of the doping rate for the 
uniform cases.\cite{SY}
For other values of the model parameters, $\theta$ and $g$ exhibit similar 
tendencies. 
}
\vskip -3 mm
\label{fig:para-theta-g}
\end{center}
\end{figure}
In this Appendix, we discuss the optimized variational parameters. 
Generally, it is not simple to extract the effects of individual 
parameters from many parameters because of 
the complicated interplay 
and redundancy. 
Here, we take up several parameters whose roles are well interpreted: 
the relations between the parameters controlling 
the onsite charge density ($\theta$ and $g$) and spin 
correlation ($\Delta_{\rm AF}$ and $\beta$), and the 
band parameters. 
\par

Figures \ref{fig:para-theta-g}(a) and \ref{fig:para-theta-g}(b) show 
the optimized values of $\theta$ and $g$ versus $V/t$, respectively. 
Because the Gutzwiller parameter $g$ only controls the double occupancy 
and equally works on H and I sites, it mainly copes with the effect 
of $U$ and 
it depends on $V/t$ only weakly: $g\sim 0.20$ -- $0.25$. 
In contrast, $\theta$ largely depends on $V/t$, because it works only 
on the I sites and manages not only doublons but also 
a single electron. 
For $V<V_U^-$ ($\sim -U$), $\theta$ rapidly increases as $|V|$ increases 
so as to make the I sites be doubly occupied at the cost of 
energy of $U$. 
This cost is balanced by $g$, which gradually decreases. 
For $V_U^-<V<V_{\rm M}$ ($\sim 0$), the effect of $V$ is almost screened 
out by the strong repulsion of large $U$, as discussed in 
Ref.~\citen{proceedings1}. 
Because the I sites prefer to be singly occupied ($U>|V|$), 
$n_{\rm imp}$ is 
roughly at 1 (Fig.~\ref{fig:density}),\cite{note-nimp} and 
various quantities slowly change as $V/t$ decreases from zero. 
Consequently, the properties of the uniform case ($V=0$) 
are preserved in this regime. 
The regime $V_{\rm M}<V<V_U^+$ ($\sim U$) is characterized by insulating 
nature or at least much less conductive nature, as illustrated in 
Fig~\ref{fig:schematic-3}(b) and considered in Sect.~\ref{sec:nk}. 
The energy gain in this regime is mainly achieved by 
(i) the reduction of potential energy, namely, of doublons 
(Fig.~\ref{fig:d-delimp}), 
(ii) the reduction of nearest-neighbor hopping energy that changes the 
number of doublons (creation and annihilation processes of D-H pairs, 
not shown), 
and (iii) almost vanishing of diagonal-hopping energy, which is brought 
about by formation of a robust AF order. 
The diagonal-hopping energy becomes positive definite for $V>V_U^+$ 
(not shown). 
The above types of energy gain (i) --(iii) are characteristic of AF Mott 
insulators.\cite{YOT,SY} 
$\theta$ and $g$ work for reducing these energy gains: 
the occupation of I sites is facilitated by a large value of $\theta$ 
($>1$), which results in the single occupation in H sites.
The creation of transient nearest-neighbor D-H pairs is promoted by slight 
increase in $g$. 
For $V>V_U^+$, $\theta$ becomes less than $1$ to avoid the occupation of 
I sites by electrons, which is disadvantageous for $V>U$. 
Consequently, hopping between H sites and I sites is markedly weakened 
and hopping (of doublons) within H sites is enhanced (not shown), 
resulting in a metallic phase [AF-D(M)]. 
In this phase, the state is little changing if $V/t$ is varied. 
\par

\begin{figure}[t] 
\begin{center}
\vskip 3mm
\hskip -1.0mm
\includegraphics[width=7.51cm]{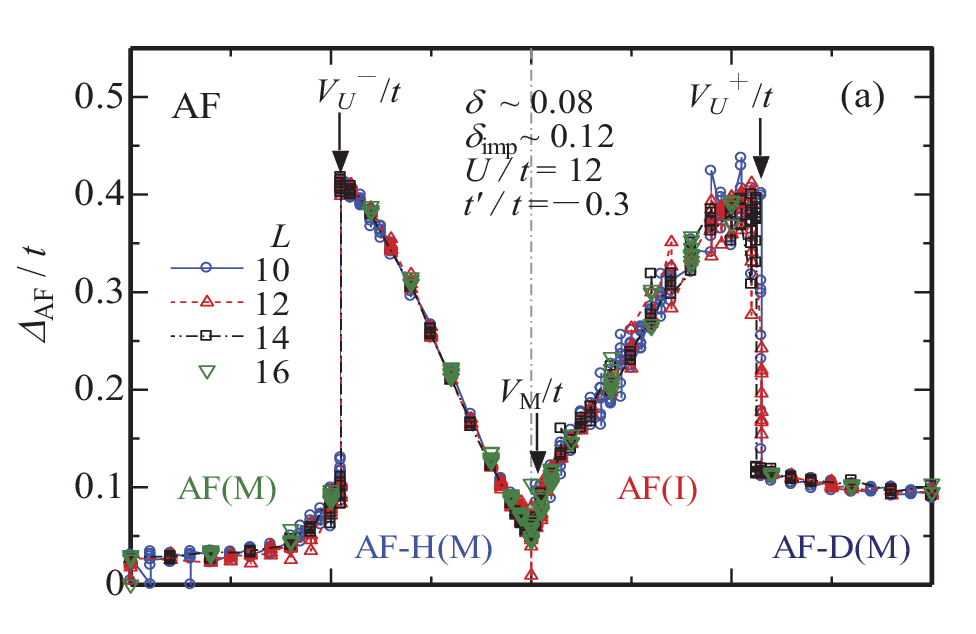} 
\vskip -3.0mm
\includegraphics[width=7.55cm]{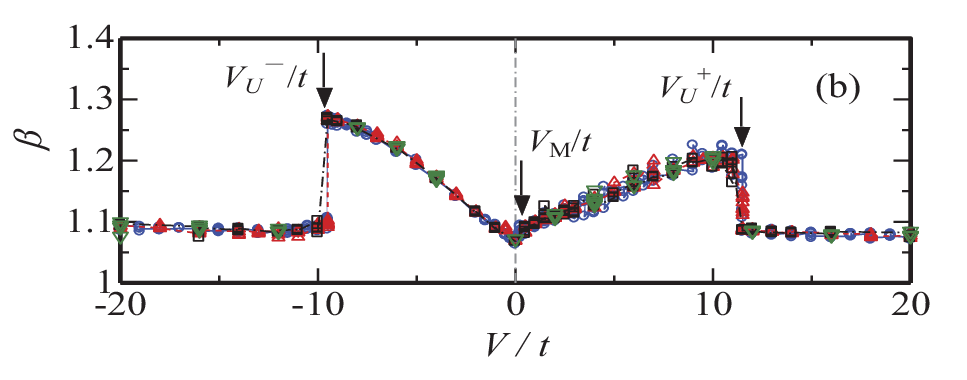} 
\vskip -3.5mm
\caption{(Color online) 
Optimized variational parameters that control spin correlation, 
(a) $\Delta_{\rm AF}$, and (b) $\beta$, versus $V/t$ for the case (iii) 
($\delta_{\rm imp}>\delta$). 
The anomalies corresponding to $V_U^\pm/t$ and $V_{\rm M}/t$ are indicated 
by arrows. 
For other values of the model parameters, $\Delta_{\rm AF}$ and $\beta$ 
exhibit similar tendencies. 
}
\vskip -5 mm
\label{fig:para-Del-beta}
\end{center}
\end{figure}
Figure \ref{fig:para-Del-beta} shows variational parameters controlling 
global ($\Delta_{\rm AF}/t$) and local ($\beta$) spin correlations as 
functions of $V/t$. 
The behavior of $\Delta_{\rm AF}/t$, which is the main source of AF order, 
roughly corresponds to that of $m$ in Fig.~\ref{fig:m-delimp}(a). 
In contrast, $\beta$ plays a corrective role, namely, $\beta$ in this 
case works for relaxing the mean-field-type excessively rigid order 
yielded by $\Delta_{\rm AF}$. 
Recall that $\beta$ encourages ferromagnetic correlation for $\beta>1$. 
\par

\begin{figure*}[t] 
\begin{center}
\vskip 0mm
\hskip -2mm
\includegraphics[width=15.1cm]{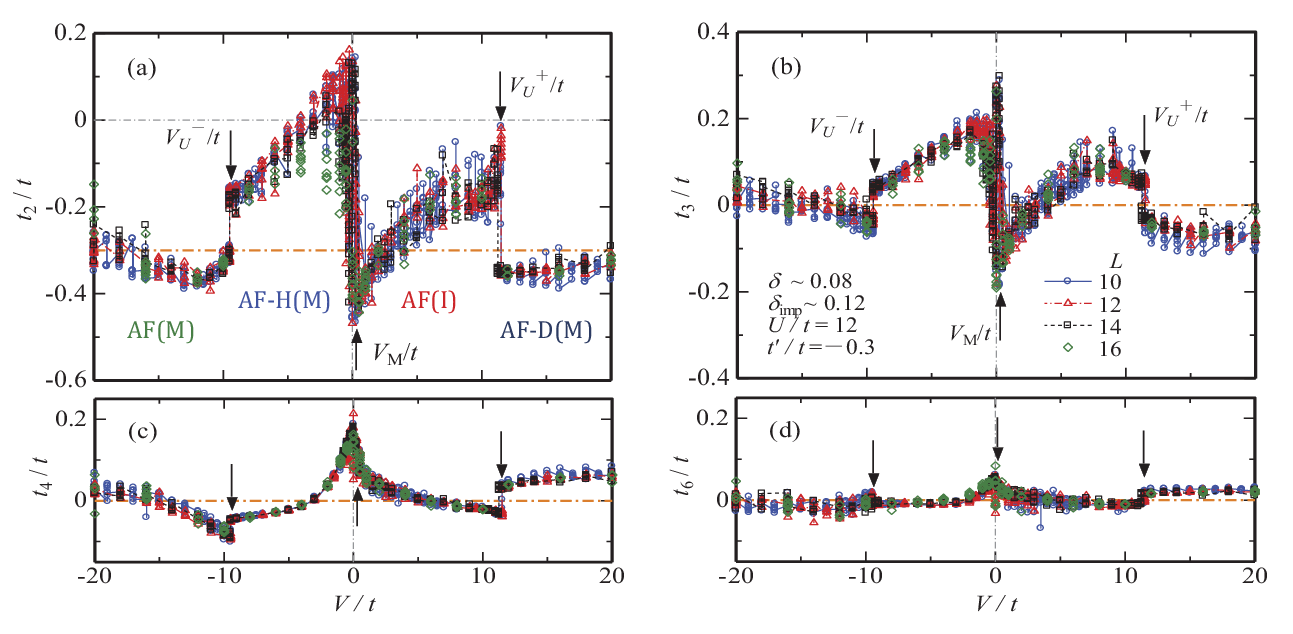} 
\vskip -3.5mm 
\caption{(Color online) 
Optimized band parameters versus $V/t$ for $t'/t=-0.3$: 
(a) $t_2/t$, (b) $t_3/t$, (c) $t_4/t$, and (d) $t_6/t$. 
The model parameters and system sizes are common among all panels; legends 
are shown in (b). 
The scales on both axes are unified in all panels. 
The original values of $t_\mu/t$ (without band renormalization) are 
indicated by orange dash-dotted lines. 
The anomalies corresponding to $V_U^\pm/t$ and $V_{\rm M}/t$ are indicated 
by arrows in each panel. 
}
\vskip -3 mm
\label{fig:para-t-a03}
\end{center}
\end{figure*}
Finally, we touch on the optimized BR parameters. 
A previous study for uniform systems\cite{SY} showed that the primary 
(diagonal) parameter $t_2/t$ is renormalized to nearly zero for 
$U>U_{\rm AF}$ in most ranges of $t'/t$ and $\delta$, for adapting 
the FS to the AF Brillouin zone, namely, satisfying the nesting condition, 
which causes large energy reduction. 
Figure~\ref{fig:para-t-a03} shows how the optimized band parameters evolve 
when $V/t$ is added for typical model parameters.\cite{note-para} 
The original (model-parameter) value is indicated with an 
orange dash-dotted line in each panel. 
The diagonal-hopping parameter $t_2/t$ shown in (a) exhibits a large 
abrupt change at $V=V_{\rm M}$ ($\gtrsim 0$). 
$t_2/t$ approaches nearly zero from the AF-H(M)-phase side in accordance 
with the uniform cases as mentioned above, whereas $t_2/t$ approaches 
a value lower than the original value $-0.3$ from the AF(I)-phase 
side ($V\rightarrow V_{\rm M}$). 
It is found that a minimum of $E$ for $U>U_{\rm AF}$ and $V/t\sim 0$ is 
obtained by various combinations of $t_\mu/t$'s that lead to an identical 
electron configuration in the $\bf k$ space. 
At the phase boundaries of $V=V_{\rm M}$ and $V_U^\pm$, the optimized 
values of $t_\mu/t$ exhibit discontinuities, indicating the filling of 
${\bf k}$ points is transformed. 
We also become aware that $t_2/t$ [Fig.~\ref{fig:para-t-a03}(a)] and 
$t_3/t$ [Fig.~\ref{fig:para-t-a03}(b)], which are hoppings within the same 
sublattice, similarly behave as a function of $V/t$, whereas 
$t_4/t$ [Fig.~\ref{fig:para-t-a03}(c)] and $t_6/t$ 
[Fig.~\ref{fig:para-t-a03}(d)], which connect different sublattices, 
exhibit mutually similar behavior, but behave independently of $t_2/t$ 
and $t_3/t$. 
The BR effect weakens as the range of hopping becomes longer, and becomes 
qualitatively negligible for $\mu>6$. 
\par



\begin{thebibliography}{9}
\bibitem{disorder}
Most studies of disorder effects on strongly correlated systems have been
interested chiefly in the transitions from Anderson insulators to Mott 
insulators as the correlation strength increases using the Anderson-Hubbard 
model,\cite{Vollhardt,Becca,Shinaoka,Suarez,Karmakar,Liu} and 
the effect of disorder on anisotropic superconductivity with reference to 
cuprate superconductors.\cite{Maier,Garg,Fukushima,Miyake} 
Here, among numerous contributions, we cite only few below.
\bibitem{note-PLCCO} Here, we consider two types of impurities in 
T'-structure compounds (PLCCO etc.) as shown in Fig.~\ref{fig:loci}(b) 
in Appendix\ref{sec:cuprates}.
Namely, substituted Ce atoms as carrier dopants and apical oxygen atoms. 
In this discussion, the number of ($+e$-charged) Ce atoms has to be 
sufficiently larger than that of apical ($-2e$-charged) O atoms for 
satisfying the condition that the carriers in the conduction band 
should be electrons. 
As a first approximation, $V$ from Ce atoms is assumed to be negligible 
in view of the Cu-impurity distance, and only $V$ 
from O atoms is taken into account.
\bibitem{Vestimate} For simplicity, we assume that a dopant has the 
elementary charge $|q|=1.6\times10^{-19}$C and the distance 
between the dopant and a Cu site $r$ is 6\AA. 
Then, the magnitude of the electrostatic potential a conduction electron 
experiences at the impurity site is roughly estimated as, 
\begin{equation}
V=k\frac{q^2}{r}=9.0\times10^9\mbox{[Nm$^2$/C$^2$]}~
\frac{\{1.6\times10^{-19}\mbox{[C]}\}^2}
{6\times 10^{-10}\mbox{[m]}}\sim 2.4 \mbox{eV}. 
\nonumber
\end{equation}
\bibitem{note-Proj} 
Summing up, the Gutzwiller parameter $g$ ($0\le g\le 1$ in repulsive cases) 
becomes $g=0$ when ${\cal P}_{\rm G}$ completely excludes double occupation, 
and $g=1$ when ${\cal P}_{\rm G}$ is unrelated to double occupation. 
The D$\rightarrow$H binding parameter $\zeta_{\rm d}$ 
($0\le\zeta_{\rm d}\le 1$) in ${\cal P}_{\rm Q}$ becomes $\zeta_{\rm d}=0$ 
when D cannot exist without H in the nearest-neighbor sites, 
and $\zeta_{\rm d}=1$ when creation and annihilation of D are not at all 
affected by the electron configuration of the nearest-neighbor sites. 
For the H$\rightarrow$D binding parameter $\zeta_{\rm h}$ 
($0\le\zeta_{\rm h}\le 1$), D and H only have to be exchanged in the above.
\bibitem{bp} Because the optimized fifth-neighbor-site parameter $t_5$ 
for the $(2,2)$ hopping virtually becomes constant ($0$), we do not 
include $t_5$ in the present BR calculations.
\bibitem{note-deviation} In most of the deviating cases, electron 
configurations in VMC sweeps are captured around irrelevant metastable 
points.
\bibitem{note-size} When we need data for much larger sizes ($L\gg 16$), 
we calculate a quantity we aim at with a large $L$ (up to $30$) using 
the optimized parameters for $L=14$ or $16$. 
This is because almost all machine time is consumed in the optimization 
process for large $L$ and the optimized parameters usually depend on $L$ 
only insignificantly.
\bibitem{note-fluc} The reason for such behavior is considered as 
follows: because most of I sites are doubly occupied for $V<V_U^-$ 
[cf. Fig.~\ref{fig:schematic-1}(c)], the electron density in H sites 
approaches 
\begin{equation}
n_{\rm hst}=\frac{N-2N_{\rm imp}}{N_{\rm s}-N_{\rm imp}} \qquad 
(V\rightarrow-\infty). 
\tag{R$\cdot$1}
\label{eq:nhst-minus}
\end{equation}
Thus, the actual electron density in H sites appreciably decreases: 
e.g. $0.92~(V=0)\rightarrow 0.77~(V=-\infty)$ in the case of 
Fig.~\ref{fig:m-L-JPSJ}(b). 
This value of 0.77 is almost $\delta^{(\rm c)}$, over which the AF 
order collapses in the uniform case.\cite{SY} 
As $\delta$ approaches $\delta^{(\rm c)}$ from the large-$n$ side, 
$m$ abruptly decreases and the fluctuation increases, as will be 
discussed in Appendix\ref{sec:param}. 
For later use, we note the opposite limiting value: 
$n_{\rm hst}=N/(N_{\rm s}-N_{\rm imp})$ for $V/t=\infty$.
\bibitem{note-midV} 
We infer from Fig.~\ref{fig:m-del-comp} that, as $\delta$ increases, 
$m$ for $V_U^-<V<V_U^+$ also decreases and vanishes at a large 
value of $\delta^{\rm (c)}$ compared with the uniform case ($V=0$) of 
$\delta^{(c)}\sim 0.3$.
\bibitem{note-perc} 
As we pointed out in Ref.~\citen{proceedings4}, the state for 
$V_{\rm M}<V<V_U^+$ and $\delta_{\rm imp}>\delta_{\rm perc}\sim 0.407$
 (percolation threshold) becomes metallic, because partially filled 
I sites are globally connected through percolation, although 
the percolating state cannot be checked using the present $\Psi$.
\bibitem{note-alpha0} The values of $V_U^\pm/t$ and $V_{\rm M}/t$ are 
almost unchanging also for $t'/t=0$.
\bibitem{note-case-equal} Near PM-AF boundaries, $m$ is greatly  
suppressed especially for small $|t'/t|$. 
Even for $\delta_{\rm imp}/\delta=1$, where AF orders tend to be robust, 
a PM state appears for $-0.025\lesssim t'/t\lesssim 0.125$ 
($U/t=12$, $V/t=-16$, $\delta=0.08$).
\bibitem{note-itin} Minutely speaking, 
in view of percolation, the part of H sites (I sites) 
is possibly itinerant for $0<\delta_{\rm imp}<1-\delta_{\rm perc}$ 
($\delta_{\rm perc}<\delta_{\rm imp}<1$). 
Therefore, it is possible that both parts are itinerant for 
$\delta_{\rm perc}<\delta_{\rm imp}<1-\delta_{\rm perc}$.
\bibitem{note-(ii)} For $V>V_{\rm M}$, especially, for small $V/t$, 
$n_{\rm hst}$ and $n_{\rm imp}$ tend to deviate from 1 and 0, 
respectively [Fig.~\ref{fig:density}(b)]. 
The cause of it is the virtual electron hopping processes 
H$\rightarrow$I$\rightarrow$H as a second-order perturbation of 
order $t^2/V$ from configurations of singly occupied H sites. 
As a result, H sites [I sites] are virtually (transiently) occupied 
by holons [electrons].
\bibitem{note-(ii)a} In the insulating regime, especially, for 
$\delta_{\rm imp}/\delta=1$, the expectation values of various 
quantities as well as variational parameters notably depend on impurity 
configurations.  
Among the variational parameters, variations of $\zeta_{\rm d}$ and 
$\zeta_{\rm h}$ are conspicuous and closely connected with the variation 
of energy.
When $\zeta_{\rm d}$ and $\zeta_{\rm h}$ decrease, the energy gain 
in creating and annihilating processes of D-H pairs (D-H processes)
increases, which are the primary contribution to the energy gain 
in Mott insulating phases. 
Although I sites are mostly occupied by holons in the Mott insulating 
phase, these holons do not directly contribute to the D-H processes. 
Therefore, it is desirable that the holons on I sites and on H sites 
are separately treated, but not in the present trial function. 
It is probably the main cause of the large fluctuation. 
We will discuss this point in Sect.~\ref{sec:sum} again.
\bibitem{note-nhst} For $V_{\rm M}<V<V_U^+$ [Fig.~\ref{fig:density}(c)], 
$n_{\rm hst}$ is a slowly increasing function of $V/t$ and actually 
becomes $1$ only at a point $V~(\equiv V_1)~\sim 7t$. 
For $V_{\rm M}<V<V_1$, the situation is basically similar to what is 
explained in the previous note Ref.~\citen{note-(ii)}. 
Namely, H$\rightarrow$I$\rightarrow$H processes are dominant, and 
result in $n_{\rm hst}<1$. 
On the other hand for $V_1<V<V_U^+$ ($n_{\rm hst}>1$), the second-order 
perturbation processes I$\rightarrow$H$\rightarrow$I of order $t^2/(U-V)$ 
become dominant, in which transient doublons are created in H sites. 
Such virtual doublons increase $n_{\rm hst}$ as $V/t$ increases. 
The effect of these processes is inferior for $V<V_1$.
\bibitem{mu-chi} 
Frequently used indicators of Mott transitions are ($n$ dependences of) 
chemical potential $\mu=\frac{\partial E}{\partial n}$ and charge 
susceptibility $\chi^{-1}=\frac{\partial^2E}{\partial n^2}$, which are 
derivatives with respect to $n$. 
In this paper, we did not check the change of the state by solely 
varying $\delta$ ($n$) with the other parameters fixed (the FC-type case 
in Fig.~\ref{fig:Mott} applies), because the phases are sensitive to 
the other parameters, especially, $\delta_{\rm imp}/\delta$ near Mott 
transitions, as we mentioned in Sect.~\ref{sec:density}. 
Conversely, if one fixes the value of $\delta_{\rm imp}/\delta$, as in 
Fig.~\ref{fig:m-del-comp}, treatment of $\mu$ and $\chi$ becomes 
complicated. 
In addition, system-size dependence and fluctuation among samples 
have to be carefully checked in those cases. 
We leave $n$ dependence including $\mu$ and $\chi$ for future studies.
\bibitem{note-fragile} 
In this connection, the AF order decays as 
$\delta_{\rm imp}/\delta$ increases for $|V|>|V_U^\pm|$, as discussed 
regarding Fig.~\ref{fig:m-delimp} in Sect.~\ref{sec:dimp}. 
We will take up this point again in the case of $t'/t=0.3$.
\bibitem{note-ii} 
In Fig.~\ref{fig:PD-ap03}, we discuss the case of 
$\delta_{\rm imp}/\delta=1.5$. 
Instead, if a case of $\delta_{\rm imp}/\delta\lesssim 1.0/0.8=1.25$ 
is considered, we find from Fig.~\ref{fig:PD-dimp-V}(b) that the 
AF-H(M) phase will occupy the area of $V<V_U^-$ in Fig.~\ref{fig:PD-ap03}, 
similarly to the AF(M) phase in Fig.~\ref{fig:PD-u12-a03}(c).
\bibitem{note-dense} 
Reliable results are not obtained using the present $\Psi$ for 
$n_{\rm imp}\gtrsim 0.42$, where current may also flow 
through the I sites, owing to large fluctuation in VMC. 
In the same manner as in the case of percolation, the cause of fluctuation 
is probably that the many-body factors ${\cal P}$ in Eq.~(\ref{eq:Jastrow}) 
cannot treat I and H sites independently.
\bibitem{note-AFM} 
As for the magnitude of discontinuity at FS's ($Z_{\bf k}$), the situation 
in this PM(M) state ($V>V_U^+$) is the same as that in the PM(M) state 
for ($V<V_U^-$) discussed in Ref.~\citen{note-AF}: 
$Z_{(\frac{\pi}{2},\frac{\pi}{2})}>Z_{(\pi,0)}$.
\bibitem{note-PM} We omit the area for $V<0$ from 
Fig.~\ref{fig:PD-u12-a03-para}, because the whole areas are occupied by 
the PM(M) phase. 
We confirmed, for $t'/t=+0.3$, similar discussions hold.
\bibitem{note-more} One finds, owing to the symmetry of the system, that 
a similar discussion holds for cases of more-than-half filling.
\bibitem{note-nimp} In this regime of $V/t$, low-energy excitation 
processes from the configuration of singly occupied I sites are 
reverse of the comment in Ref.~\citen{note-nhst}. 
Let the value of $V$ at which $n_{\rm imp}$ becomes $1$ be $V_{-1}$. 
Then, for $V_{-1}<V<V_{\rm M}$, virtual electron hoppings 
I$\rightarrow$H$\rightarrow$I as second-order perturbation processes 
of order $t^2/|V|$ are dominant, which make transient holons in I sites. 
This results in $n_{\rm imp}<1$. 
On the other hand for $V_U^{-}<V<V_{-1}$, second-order perturbation 
processes H$\rightarrow$I$\rightarrow$H of order $t^2/(U-|V|)$ 
become dominant, which create transient doublons in I sites and result 
in $n_{\rm imp}>1$.
\end{thebibliography}
\end{document}